\documentclass[lettersize,journal]{IEEEtran}
\usepackage{amsmath,amsfonts,amssymb}
\usepackage{algorithmic}
\usepackage{algorithm}
\usepackage{array}
\usepackage[caption=false,font=normalsize,labelfont=sf,textfont=sf]{subfig}
\usepackage{textcomp}
\usepackage{stfloats}
\usepackage{url}
\usepackage{verbatim}
\usepackage{graphicx}
\usepackage{tabularx}
\usepackage{cite}
\usepackage{booktabs}
\usepackage{orcidlink}
\usepackage{pifont}

\usepackage{amsthm} 

\begin{document}

\title{SSTO: Secure and Stable Task Offloading Scheme for Blockchain-Enabled Vehicular Edge Computing}

\author{
Jiahao Zeng
, Zhenkui Shi$^{*}$, Enhao Ning, Songping Wang, Bineng Zhong and
Xiantao Hu 

\thanks{*Corresponding author.}
\thanks{Jiahao Zeng, Zhenkui Shi, Bineng Zhong and Xiantao hu 
are with the Key Laboratory of Education Blockchain and Intelligent Technology, Ministry of Education, and the Guangxi Key Laboratory of Multi-Source Information Mining and Security, School of Computer Science and Engineering, Guangxi Normal University, Guilin 541004, China (e-mail: zengjh@stu.gxnu.edu.cn; shizhenkui@gxnu.edu.cn; bnzhong@gxnu.edu.cn; huxiantao@stu.gxnu.edu.cn).}
\thanks{Enhao Ning is with University of Science and Technology Beijing, China. (e-mail: 
ningenhao@xs.ustb.edu.cn).}
\thanks{Songping Wang is with School of Software, Beihang University, China (e-mail: theone@buaa.edu.cn).}

}


\markboth{Journal of \LaTeX\ Class Files,~Vol.~14, No.~8, August~2021}%
{Shell \MakeLowercase{\textit{et al.}}: A Sample Article Using IEEEtran.cls for IEEE Journals}

\IEEEpubid{0000--0000/00\$00.00~\copyright~2021 IEEE}

\maketitle

\begin{abstract}
Vehicular Edge Computing (VEC) has the ability to enhance computation offloading and resource sharing and has received extensive attention in smart city and intelligent transportation applications. However, due to vehicle mobility and edge node heterogeneity, it is challenging to guarantee service vehicle security and system stability. To address these challenges, this paper proposes a new secure and stable task offloading (SSTO) scheme for blockchain-based VEC systems. To address security concerns, we leverage blockchain technology to design a lightweight consensus mechanism and a filtering algorithm to alleviate the time-consuming consensus process and filter malicious vehicles, prevent malicious attacks, and ensure the safety of vehicles. 
To ensure the stability of the system during cooperative offloading and improve the quality of service, we express the task offloading problem as a Mixed-Integer Nonlinear Programming (MINLP) problem per slot and use Lyapunov optimization techniques and Deep Reinforcement Learning (DRL) to solve this multi-stage time-slot scheduling problem to satisfy all long-term constraints of the VEC system. Simulation results show that our scheme stabilizes all queues in the system while ensuring the security of the system, achieving optimal computing performance.
 
\end{abstract}

\begin{IEEEkeywords}
Vehicular edge computing, blockchain, deep reinforcement learning, Lyapunov optimization, task offloading.
\end{IEEEkeywords}

\section{Introduction}

\IEEEPARstart{I}{n} recent years, the Internet of Vehicles (IoV), as a core enabling technology of intelligent transportation systems (ITS), has achieved remarkable advancement, facilitating seamless task sharing and collaboration among vehicles, traffic management systems, and the cloud \cite{9095319,qiao2023traffic,9115882}. By offloading computation tasks to the network edge, vehicular edge computing (VEC) has emerged as a highly promising paradigm for overcoming the inherent limitations of traditional vehicular cloud computing, particularly for latency-sensitive applications such as collision warning and adaptive cruise control \cite{lang2025towards,9351684,9591490,9723463,11417924}. In practice, the core value of VEC lies in reducing end-to-end task latency to the millisecond level while significantly lowering on-board energy consumption through proximity-based offloading, thereby extending device endurance and enhancing service reliability. However, the dynamic nature of vehicular networks—characterised by vehicle mobility and edge-node heterogeneity—poses severe challenges to both the security and long-term stability of VEC systems.

Existing VEC systems face two fundamental and closely interrelated challenges. First, security threats. The distributed nature of task offloading inherently involves a large number of heterogeneous vehicles and edge nodes, where untrustworthy or malicious participants may exfiltrate sensitive data such as real-time locations, driving behavioural patterns, and system vulnerabilities \cite{10111050}. Malicious nodes may tamper with blockchain records; launch DDoS attacks that cause task backlog and system paralysis; disguise their behaviour to accumulate inflated reputation scores before initiating attacks; or slander legitimate nodes to disrupt resource allocation. Second, stability challenges. Even in the absence of adversarial behavior, the random fluctuations of vehicle mobility and channel conditions render task offloading an extremely complex mixed-integer nonlinear programming (MINLP) problem. Most existing approaches focus exclusively on minimizing short-term delay and energy consumption while neglecting long-term queue stability and fair scheduling, which inevitably leads to queue backlog accumulation and eventually leads to system overload \cite{9136780,zhu2024optimization,10380748,10354525}.

More critically, these two categories of problems are not independent but are deeply coupled: malicious nodes exacerbate queue instability by injecting fraudulent tasks and disrupting offloading collaborations, resulting in significantly increased task completion latency and markedly elevated energy consumption at edge nodes due to redundant transmissions and repeated processing; meanwhile, a system already under stability pressure becomes more vulnerable to exploitation by adversarial attacks. Although substantial independent progress has been made in blockchain-based security mechanisms \cite{9095319,10908658,10196053,10416344,10630602,10620746,10293790,10400987} and Lyapunov-based stability optimization \cite{10480673,10599096}, prevailing schemes generally address these two concerns in isolation: some focus solely on security assurance without resolving dynamic resource allocation \cite{11152637,10495177,11098762,11314761,10400987}; others optimize stability metrics without considering how malicious behaviors undermine the optimization process. This decoupling incurs a dual penalty in practical deployments: consensus latency introduced by security mechanisms encroaches upon the execution budget of latency-sensitive tasks; conversely, stability optimizations that disregard security threats suffer from scheduling strategy failure under attack, triggering massive retransmissions and unnecessary energy dissipation.

\IEEEpubidadjcol

In response to this coupled challenge, we propose a secure and stable task offloading (SSTO) framework, in which security guarantees and long-term stability are co-designed rather than treated as independent objectives. The core philosophy of SSTO is to drive stability optimization through security awareness: the reputation filtering outcomes from the blockchain layer are directly embedded into the feasibility constraints of Lyapunov optimization, enabling seamless coordination between malicious node exclusion and queue-aware scheduling, such that nodes identified as malicious are seamlessly substituted in the offloading plan without inducing any queue disturbance. Meanwhile, block verification strategies are aligned with the per-time-slot optimization horizon of Lyapunov drift, bounding consensus overhead within the real-time scheduling budget. Building upon this design, Lyapunov drift bounds provide theoretically grounded reward shaping signals for the DDPG agent, guaranteeing strict queue stability bounds even under adversarial task injection. From a deployment perspective, this design yields two direct benefits: lightweight consensus confines security verification overhead within the latency budget, while the DDPG policy under Lyapunov constraints achieves energy-efficient allocation of offloading paths while preserving queue stability, thereby reducing unnecessary energy consumption at vehicular terminals. The main contributions of this paper are summarized as follows:

\begin{itemize}
    \item We propose SSTO, a cooperative VEC framework that jointly optimizes security and stability by embedding reputation filtering into Lyapunov optimization, enabling measurable latency reduction and energy savings.
    \item  We design a lightweight reputation consensus mechanism with dynamic filtering, which resists collusion, camouflage, oscillation, and Sybil attacks while confining consensus delay within per-slot latency budgets. The filtering results serve as feasibility constraints for Lyapunov optimization, preserving stability under adversarial conditions.
    \item We formulate task offloading as a long-term MINLP and propose a Lyapunov-DDPG solver: Lyapunov optimization decomposes long-term constraints into per-time-slot subproblems and provides principled reward shaping via drift bounds, achieving joint latency-energy optimization with improved convergence under non-stationary vehicular conditions.
    \item We evaluate SSTO using real-world Singapore LTA Traffic Count data across multiple road intersection scenarios. Results demonstrate that SSTO outperforms baseline schemes in task completion delay, queue stability, and security resilience under high traffic density.
\end{itemize}

The rest of the paper is organized as follows. Section \ref{Se:2} discusses related research. Section \ref{Se:3} describes the offloading scenario for blockchain-based VEC computation. The proposed lightweight blockchain-based malicious node filtering algorithm is described in Section \ref{Se:4}. Section \ref{Se:5} presents our computational offloading algorithm. Section \ref{Se:6} analyzes the simulation results from different perspectives. Finally, Section \ref{Se:7} concludes this article.

\section{Related Work}\label{Se:2}
This section surveys representative studies on security and stability in VEC systems, delineating the research gap that motivates our co-design approach.

\subsection{Security and Privacy Enhancement in VEC}

Existing research on securing VEC systems can be classified into three strands: blockchain/federated learning (FL)-based privacy preservation, consensus and trust management, and mobility-aware secure handover.

\textbf{Blockchain and Federated Learning for Security.}
A substantial body of work employs blockchain or FL to safeguard data privacy in VEC~\cite{10416344,10630602,10620746,10293790,zeng2025personalized}.
Sikarwar et al.~\cite{10196053} proposed SecEdge, a hybrid edge-cloud architecture enabling secure data transfer, while Abou El Houda et al.~\cite{10414404} FL with a blockchain-based reputation system to ensure reliable edge collaboration.
Chen et al.~\cite{10744213} further developed a distributed edge intelligence (DEI) framework incorporating proof-of-knowledge and pBFT, demonstrating improved scalability. Other works adopt blockchain-embedded offloading mechanisms to jointly optimize privacy protection and offloading cost~\cite{10668860,liu2025consortium}.
However, these works predominantly treat security as a static node-level property and provide no formal guarantees of long-term queue stability under dynamic resource contention.

\textbf{Consensus Mechanisms and Trust Management.}
Another thread focuses on lightweight consensus and reputation design for vehicular networks~\cite{11152637,10495177,8489897}.
Wei et al.~\cite{11098762} proposed a game-theoretic dynamic PoW algorithm in which Road Side Units (RSUs) evaluate mutual credibility via forgetting and penalty factors, mitigating Byzantine interference in data sharing.
Li et al.~\cite{11314761} designed SLIM, a stateless sharded consensus mechanism with Stackelberg-game-based resource allocation, improving fault tolerance while reducing per-node overhead.
Related efforts further enhance consensus efficiency and reputation management for IoV~\cite{9720111,10681200}.
Notwithstanding these advances, security guarantees are largely confined to the consensus layer, leaving the task offloading decision process vulnerable even when consensus integrity is maintained.

\textbf{Mobility-Aware Secure Handover.}
More recent studies address security during vehicle handover between RSUs~\cite{10111050,9827596,10318370}.
These works ensure offloading continuity and data integrity across coverage boundaries, confirming that mobility-induced security challenges are well recognized.
Nevertheless, they operate at the link layer—treating security as a channel property rather than a node behavior property—and therefore do not mitigate adversarial actions such as false task injection or reputation manipulation, which manifest at the application and scheduling layers~\cite{9827596,10547651}.

In summary, across all three strands, the interplay between malicious node behavior and system-wide queue dynamics remains insufficiently addressed, underscoring the necessity of a co-design paradigm that unifies security filtering with stability-aware scheduling.

\subsection{System Stability in VEC Networks}

In parallel, an independent body of work focuses on optimizing system stability using Lyapunov optimization and Deep
Reinforcement Learning (DRL), yet typically without incorporating security constraints~\cite{9760703,9560158}.

\textbf{Lyapunov-Based Stability Optimization.}
Deng et al.~\cite{9242286} proposed a dynamic throughput maximization algorithm based on perturbed Lyapunov optimization, accommodating stochastic task arrivals while providing explicit long-term performance guarantees.
Zhu et al.~\cite{zhu2024optimization} formulated vehicular task offloading as a multi-objective optimization and solved it by coupling Lyapunov functions with DRL, reducing latency and energy consumption simultaneously.
Related studies extend Lyapunov-based frameworks to joint delay-power optimization in mobile edge networks~\cite{9760703,9560158}.
However, these works implicitly assume a trusted environment; stability guarantees become fragile when malicious nodes sabotage the scheduling process itself.

\textbf{Lyapunov--DRL Hybrid Frameworks.}
Recognizing the limitations of pure approaches, recent studies combine Lyapunov optimization with DRL to obtain both theoretical guarantees and learning adaptability.
Wang et al.~\cite{10480673} integrated Lyapunov optimization with DRL to jointly optimize UAV trajectory and computational offloading.
Li et al.~\cite{10599096} proposed a two-stage framework combining Lyapunov optimization with MADDPG, delivering low-latency services in dynamic vehicular networks.
Empirical studies further demonstrate that DRL-based offloading without explicit stability constraints suffers from queue instability under high traffic volatility~\cite{9535245,10120606}.
Despite the improved convergence and stability properties afforded by these hybrid designs, they similarly presume honest participation and do not model adversarial node behavior.

Collectively, the prevailing stability-focused paradigm prioritizes delay and energy metrics under the assumption of benign participants, systematically overlooking the feedback loop between adversarial behavior and queue dynamics. This fundamental coupling between security and stability constitutes the core motivation for the SSTO framework.

\begin{figure}
\centering 
\includegraphics[width=0.45\textwidth]{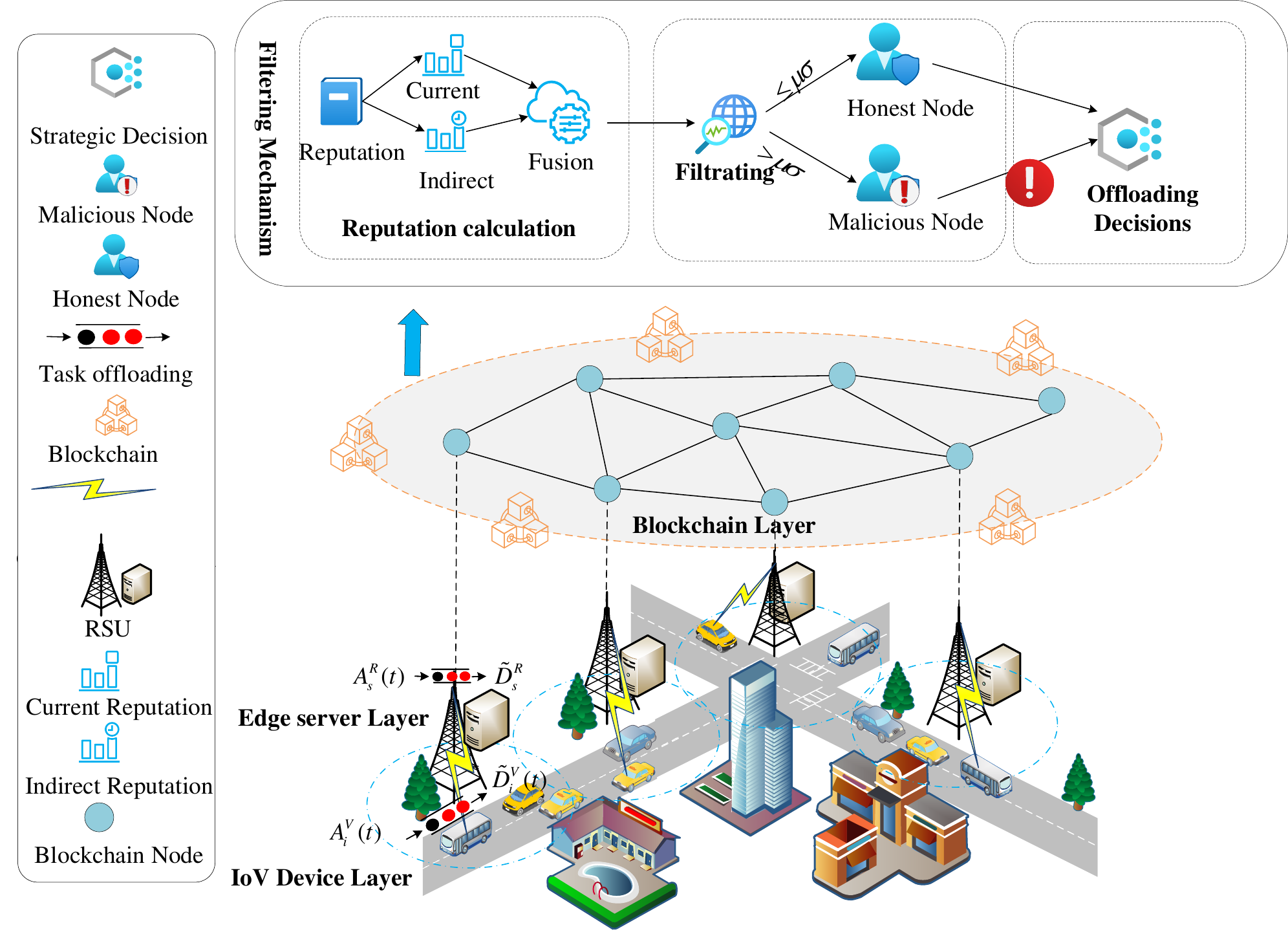} 
\caption{A Blockchain-Based Task Offloading Framework for Vehicular Edge Computing Environments.} 
\label{fig_1} 
\end{figure}

\section{System Model And Problem Formulation}\label{Se:3}
\subsection{Preliminary}
As illustrated in Fig.~\ref{fig_1}, we propose a blockchain-based VEC collaborative communication and computation framework comprising three principal components, as follows:

\begin{itemize}
    \item Blockchain Layer: This layer is the top layer of the architecture, where each vehicle and edge server is treated as a blockchain node\cite{9827596}. These nodes prevent data from being tampered with or forged through our proposed lightweight consensus mechanism and malicious node filtering mechanism, ensuring that vehicle and user identity and location information are not leaked or misused, laying the foundation for VEC to achieve safe and reliable offloading.
    \item IoV Device Layer: This layer includes an IoV network connected to the blockchain. Each device possesses a unique blockchain account to connect to the network, and wirelessly connects to edge servers and the blockchain. To meet the requirements of in-vehicle task computing, the user vehicle $v_i\in{V}, V=\{v_1,v_2,\cdots,v_n\}$ can undertake dynamic decision making.
    \item Edge server Layer: This layer mainly consists of a series of RSUs equipped with different computing units. Each RSU $r_i\in{R},R=\{r_1,r_2,\cdots,r_m\}$ is regarded as an edge server. The coverage area of adjacent RSUs overlaps slightly, and each RSU achieves full coverage of the highway\cite {9827596}. Low-latency computing services are provided to vehicles at the network edge.
\end{itemize}


In this three-tier model, each layer has its own distinct functions while maintaining tight bidirectional coupling with the others. Specifically, the Blockchain Layer provides real-time reputation assessments to the Edge Server Layer, constraining the set of admissible offloading targets; conversely, the Edge Server Layer reports offloading execution outcomes—including task completion status, observed latency, and energy consumption—back to the Blockchain Layer as evidence for reputation updates. The IoV Device Layer initiates offloading requests that are filtered by reputation constraints, and the resulting task completion feedback further refines trust evaluations. This layered co-design ensures that security filtering and stability-aware scheduling operate as an integrated, mutually reinforcing mechanism rather than independent modules. Table~\ref{tab_2} describes the key symbols and their respective definitions.

\begin{table}[ht]
\centering
\caption{Symbols and Definitions}
\begin{tabular}{@{}p{1.5cm}p{6cm}@{}}
\toprule
\textbf{Symbols} & \textbf{Definition} \\ \midrule
$q_i$ & Tasks requested by vehicle $i$  \\ 
$D_i$ & Data size of task $q_i$ \\ 
$t_i^{max}$ & Deadline of task $q_i$ \\ 
$c_l$ & CPU cycles for processing one bit data  \\ 
$A^V_i$ & Task arrival of vehicle $i$ at time $t$ \\ 
$A^R_s$ & Task arrival of RSUs $s$ at time $t$ \\ 
$\xi_i^V$ & Proportion of vehicle $i$ partially offloaded \\ 
$\xi_s^R$ & Proportion of RSUs $s$ partially offloaded \\ 
$p_i^V$ & The  power of the vehicle $i$ \\ 
$p_s^R$ & The  power of the RSUs $s$ \\ 
$P_i$ & The transmission power of the vehicle $i$ \\ 
$W_{i,s}$ & Bandwidth between vehicle $i$ and RSUs $s$\\ 
$f_i^V$ & The computing frequency of the vehicle $i$\\ 
$f_s^R$ & The computing frequency of the RSUs $s$\\ 
$t_i^V$ & Task processing time in vehicle $i$ \\ 
$t_s^R$ & Task processing time in RSUs $s$ \\ 
$e_i^V$ &  Processing energy consumption of vehicle $i$ \\
$e_s^R$ & Processing energy consumption RSUs $s$ \\
$R_i$ & Reputation value of node $i$\\
\bottomrule
\label{tab_2}
\end{tabular}
\end{table}



\subsection{Cooperative Computation Offloading Model}

When performing collaborative offloading, at each time slot $t$, vehicle $v_i$ selects offloading targets only from the honest node set $\mathcal{H}(t)$ determined by the filtering mechanism, $\xi_s^R = 0$ for all $r_s \notin \mathcal{H}(t)$. This reputation constraint directly narrows the feasible action space of the offloading problem. In turn, the offloading outcomes feed back to update reputation: successful and timely task completion generates positive feedback $\alpha$, while failure or timeout generates negative feedback $\beta$.

Given that computational resources of vehicles and edge nodes are limited, we focus on partial offloading scenarios, where the offloading ratio satisfies $\xi_i^V + \sum_{s\in\mathcal{R}} \xi_s^R = 1$ with $\xi_i^V, \xi_s^R \in [0,1]$. The local processing delay and energy consumption are:

\begin{equation}
t^V_i=\frac{c_l\xi_i^VD_i}{f_i^V(t)},\label{eq:a1}
\end{equation}
\begin{equation}
e_i^V=c_l\vartheta{f_i^V(t)}^2\xi_i^VD_i,\label{eq: a2}
\end{equation}

where $c_l$ is the number of computational cycles required to compute 1 bit of data, and $\vartheta>0$ indicates the computational energy efficiency parameter \cite{7929399}.

The uplink transmission rate between vehicle $i$ and RSU $s$ follows:

\begin{equation}
R_{i,s}=W_{i,s}\log_{2}(1+\frac{P_id^{-{\alpha}}_{i,s}h^2_{i,s}}{\sigma^2_{i,s}}),\label{eq:a3}
\end{equation}

For RSU computation, two cases are considered: (i) the vehicle is within RSU coverage and (ii) the vehicle is outside coverage and relays via an intermediate RSU. The computation delay and energy consumption are given by:

\begin{equation}
t_{i,s}^R=\begin{cases}
\frac{c_l\xi_s^RD_i}{R_{i,s}}+\frac{c_l\xi_s^RD_i}{f_{i,s}^R(t)},&V_i\in r_s\\
\frac{c_l\xi_s^RD_i}{R_{i,k}}+\frac{c_l\xi_s^RD_i}{f_{i,s}^R(t)}+\frac{c_l\xi_s^RD_i}{R_{k,s}^{r2r}},&V_i\in r_k,k\neq s
\label{eq:a4} 
\end{cases},
\end{equation}

\begin{equation}
e_{i,s}^R=\begin{cases}
\frac{c_l\xi_s^RD_iP_{i,s}}{R_{i,s}}+c_l\vartheta{f_{i,s}^R(t)}^2\xi_s^RD_i,&V_i\in r_s\\
\frac{c_l\xi_s^RD_iP_{i,k}}{R_{i,k}}+c_l\vartheta{f_{i,s}^R(t)}^2\xi_s^RD_i,&V_i\in r_k,k\neq s
\end{cases},
\end{equation}
where $R_{k,s}^{r2r}$ is wired transmission rate between RSUs $R_k$ and $R_s$, $c_l$ is the number of computational cycles required to compute 1 bit of data, and $\vartheta>0$ indicates the computational energy efficiency parameter \cite{7929399}.

The total task processing delay and energy consumption are:

\begin{equation}
t_{i}=max\{t_i^V,t_{i,s}^R,i\in{V},s\in{R}\},\label{eq:a6}
\end{equation}
\begin{equation}
e_{i}=e_i^V+\sum\nolimits_{s\in R}e_{i,s}^R,\label{eq:a7}
\end{equation}

\subsection{Queue Model}
In our scenario, we use an equal task processing strategy to ensure that all tasks have equal importance in the scheduling and execution process. This strategy ensures fairness in task processing and avoids priority deviation due to task characteristics or other factors. Each task is processed according to the established order and rules, which ensures rational allocation of system resources and efficient task execution, thus providing a consistent and high-quality service experience for all users.

Let $Q_i^V(t)$ and $E_i^V(t)$ denote the queue backlog and energy backlog of the vehicle $v_i$ at the beginning of the t-th time frame, and then the queue can be dynamically modeled as:
\begin{equation}
Q_i^V(t+1)=max\{Q_i^V(t)-\tilde{D}_i^V+A_i^V(t),0\},\label{eq:a8}
\end{equation}
\begin{equation}
E_i^V(t+1)=max\{E_i^V(t)-vp_i^V+ve_i^V,0\},\label{eq:a9}
\end{equation}
where $\widetilde{D}_i^V=min\{Q_i^V, \frac{f_i^V(t)\xi_i^V D_i}{c_l}\}$ and $Q_i^V(1)=0$ and $E_i^V(1)=0$, $p_i^V\in[0,P_{max}^V]$ is the power of the vehicle $v_i$, $v$ is a positive scaling factor, and we assume that no task is lost, which means that for any time slot $t$ there is $Q_i^V \geq 0$.

Similarly, the data queue backlog and the energy queue backlog of RSUs $r_s$ can be expressed as:
\begin{equation}
Q_s^R(t+1)=max\{Q_s^R(t)-\tilde{D}_s^R+A_s^R(t),0\},\label{eq:a10}
\end{equation}
\begin{equation}
E_s^R(t+1)=max\{E_s^R-vp_s^R+ve_s^R,0\},\label{eq:11}
\end{equation}
where $\widetilde{D}_i^R=min\{Q_s^R(t),\sum_i^V\frac{f_i^R(t)\xi_i^RD_i}{c_l}\}$ and $e_s^R=\sum_i^Ve_{i,s}^R$. Following the typical multi-queue dynamics and queueing theory's definition of stability, the computational energy consumption of RSU $r_s$, the system can be maintained in a controllable and predictable state under certain conditions without out-of-control situations such as infinite growth of queue lengths, excessive delays in service times, or system crashes, i.e., a discrete-time queue should satisfy the following conditions:
\begin{equation}
\begin{gathered}
\lim_{T\to\infty}\sum_{t=1}^{T}\frac{1}{T}\mathbb{E}[Q_i^V(t)]\leqslant\infty,\\
\lim_{T\to\infty}\sum_{t=1}^{T}\frac{1}{T}\mathbb{E}[E_i^V(t)]\leqslant\infty,\\
\lim_{T\to\infty}\sum_{t=1}^{T}\frac{1}{T}\mathbb{E}[Q_i^R(t)]\leqslant\infty,\\
\lim_{T\to\infty}\sum_{t=1}^{T}\frac{1}{T}\mathbb{E}[E_i^R(t)]\leqslant\infty.
\end{gathered}
\label{eq:12}
\end{equation}

The expectations are made for random events such as task arrivals and wireless channel fading in the system \cite{neely2010stochastic}. If the queues of all network nodes in the system are stable in this random environment, then the entire edge computing system is stable.
\subsection{Problem Formulation}
We consider the joint minimization of long-term average delay and energy consumption subject to stability constraints, and formulate the online offloading problem under task arrivals, mobility dynamics, and channel stochasticity as a multi-stage stochastic MINLP (P1).
\begin{equation*}
\begin{alignedat}{3}
P1:\min & \quad \lim_{T \to \infty} \frac{1}{T}\sum_{t=1}^{T} \mathbb{E}[t_i+e_i] & \quad\\
\text{subject to} & \quad \xi_i^V+\sum_{r\in R}{\xi_r^R}=1, & \quad & \text{(C1)} \\
& \quad \xi_i^V, \xi_r^R\in[0,1], i\in V,r\in R, & \quad & \text{(C2)} \\
& \quad t_i \leq t_i^{\max},f_i^V(t) \leq f_{\max}^V,\\
& \quad f_{i,s}^R(t) \leq f_{\max}^R,\quad \forall i, s, & \quad  & \text{(C3)} \\
& \quad \lim_{T\to\infty}\sum_{t=1}^{T}\frac{1}{T}\mathbb{E}[Q_i^V(t)]\leq\infty, \\
& \quad \lim_{T\to\infty}\sum_{t=1}^{T}\frac{1}{T}\mathbb{E}[E_i^V(t)]\leq\infty,\quad i\in V, & \quad  & \text{(C4)} \\
& \quad \lim_{T\to\infty}\sum_{t=1}^{T}\frac{1}{T}\mathbb{E}[Q_s^R(t)]\leq\infty,\\
& \quad \lim_{T\to\infty}\sum_{t=1}^{T}\frac{1}{T}\mathbb{E}[E_s^R(t)]\leq\infty,\quad s\in R, & \quad  & \text{(C5)} \\
& \quad p_i^V\in[e_i^V,P_{\max}^V], p_{i,s}^R\in[e_{i,s}^V,P_{\max}^R],\forall i, s. & \quad & \text{(C6)}
\end{alignedat}
\end{equation*}

The first two of these constraints (C1 and C2) focus on the need for partial offloading of variables, balancing local computation with remote processing. The third constraint (C3) concerns the offload time and frequency of CPU computation for vehicles and RSUs, ensuring that tasks are processed within a reasonable time. The fourth and fifth constraints (C4 and C5) ensure the stability of the system queue and prevent the queue length from growing indefinitely. The sixth constraint (C6) limits the performance of computational tasks to optimize energy efficiency. Problem P1 is obviously very difficult to solve due to the stochastic nature of the dynamic environment and the presence of boundary operations and segmentation functions in the delay model. This complexity stems from the uncertainty of the environment and the presence of non-continuous functions in the model, making it difficult to solve the problem directly. 

In Section \ref{Se:5}, we analyze the problem using Lyapunov theory and propose a solution based on DRL to effectively deal with the complexity and dynamics of the problem.

\section{Blockchain-based Node Filtering Design}\label{Se:4}
\begin{figure}[!]
\centering 
\includegraphics[width=0.45\textwidth]{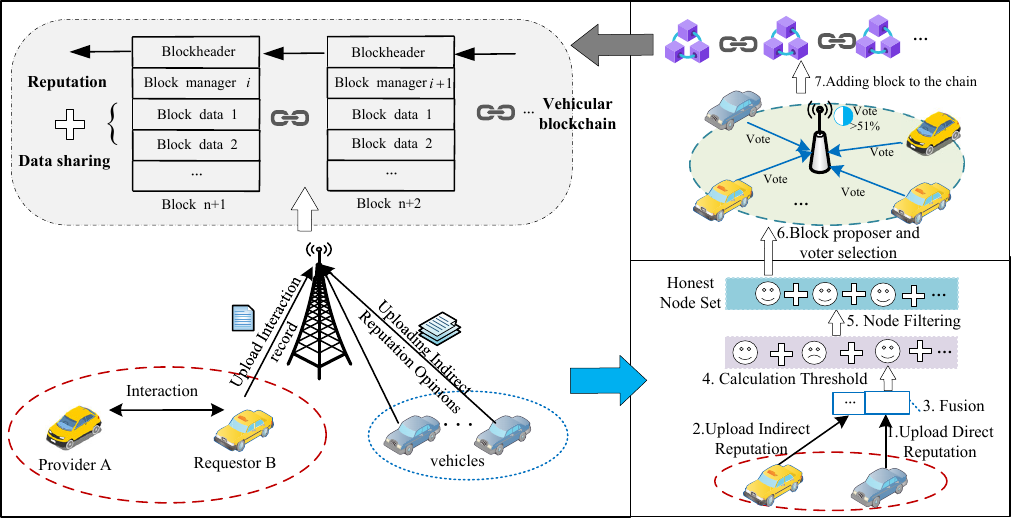} 
\caption{The Malicious node filtering and lightweight reputation consensus mechanism in our blockchain-based VEC system.} 
\label{Fig_2} 
\end{figure}

This section presents a blockchain-based trust management mechanism \cite{8489897} grounded in subjective logic theory for filtering malicious nodes and securing the consensus process. As illustrated in Fig.~\ref{Fig_2}, each vehicle forms a reputation assessment by combining direct interaction evidence with indirect opinions from other task publishers. Nodes with abnormal reputation values are excluded from task offloading, while higher-reputation nodes are prioritized as block proposers, and an efficient one-to-many voting mechanism is adopted during block verification. Algorithm~\ref{alg:combined} gives the pseudocode of the mechanism.

\subsection{Calculation of Reputation Value Based on Subjective Logic}
We represent the trust of a user vehicle $v_i$ to a service vehicle $v_j$ or an edge server $r_j$ as a triple $w_{i\to j}=\{{b_{i\to j},d_{i\to j},u_{i\to j}}\}$, where $b_{i\to j},d_{i\to j},u_{i\to j}\in[0, 1]$ represent trust, distrust, and uncertainty, respectively. This triple satisfies $b_{i\to j}+d_{i\to j}+u_{i\to j}=1$. To suppress negative interactions, the weight of negative feedback $\zeta > \eta$ (where $\eta+\zeta=1$), $w_{i\to j}$ can be calculated by the following equation:

\begin{equation}
\begin{cases}
b_{i\to j} &=(1-u_{i\to j})^{\frac{\eta\alpha}{\eta\alpha+\zeta\beta}}\\
d_{i\to j} &=(1-u_{i\to j})^{\frac{\zeta\beta}{\eta\alpha+\zeta\beta}}\\
u_{i\to j} &=1-s_{i\to j}    
\end{cases},\label{eq:a14}
\end{equation}

where $\alpha,\beta$ represents the number of positive and negative feedbacks, respectively, and $s_{i,j}$ is the probability of successful transmission of the data packet during the communication process. Note that positive feedbacks here include successful task offloading between user vehicles and service nodes, fast response time of service nodes to requests, continuous and stable service provision, and cooperative perception through information sharing. 


Accordingly, the direct reputation of $v_i$ on $ v_j$ or $r_j$ can be calculated using the following equation:
\begin{equation}
R_{i\to j}^t=b_{i\to j}+\varsigma u_{i\to j},\label{eq:a15}
\end{equation}
where $\varsigma$ denotes the effect of uncertainty evidence on reputation.
To mitigate the recency bias in reputation aggregation, we design a dynamic decay factor $\tau$ and employ an exponentially weighted moving average scheme for direct reputation estimation:

\begin{equation}
\tau=k[1+tanh(R_{i\to j}^t-R_{i\to j}^{t-1})]+\delta,\label{eq:a16}
\end{equation}
\begin{equation}
R_{i\to j}=(1-\tau)R^t_{i\to j}+\tau R^{t-1}_{i\to j},\label{eq:a17}
\end{equation}
where the range and minimum value of  $k$ and $\delta$ are used to determine the attenuation factor. When $R^t - R^{t-1} > 0$, $\tau$ increases (slow reputation gain); when $R^t - R^{t-1} < 0$, $\tau$ decreases (rapid reputation loss)—reflecting the principle that reputation is easy to lose but hard to gain.



We further incorporate indirect reputation to address information sparsity and subjective trust heterogeneity among vehicles. Let $\bar{\omega}$ denote the acceptance weight of third-party recommendations. Aggregating trust evaluations from multiple vehicles, the indirect reputation $R^{rec}_{x\rightarrow j}$ of vehicle $j$  as assessed by vehicle $x$  is given by:

\begin{algorithm}[!t]
\caption{Reputation-based Blockchain Consensus with Malicious Node Filtering}
\label{alg:combined}
\begin{algorithmic}[1]
\REQUIRE Historical reputation $\mathcal{R}_i$ for each node $i \in \mathcal{P}$
\ENSURE Selected proposer node, updated blockchain

\STATE \textbf{Initialization:}honest node sequence $\mathcal{H} $,constants $k$, $\delta$, and $\mu$
\FOR{each node $j \in \mathcal{P}$}
    \STATE Calculate and update $R_{i\to j}$ using Eqs. \eqref{eq:a15} - \eqref{eq:a19}
\ENDFOR

\FOR{each node $j \in \mathcal{P}$}
    \STATE Calculate $\bar{R}_j$ and $\sigma_j$ using Eqs. \eqref{eq:a20} and \eqref{eq:a21}
\ENDFOR
\STATE Compute threshold $\sigma$ using Eq. \eqref{eq:a22}

\FOR{each node $j \in \mathcal{P}$}
    \IF{$|R_j - \bar{R}_j| \le \mu \sigma$}
        \STATE Add $j$ to $\mathcal{H}$
    \ENDIF
\ENDFOR
\STATE Select node with highest $R_j$ from $\mathcal{H}$ as proposer
\IF{multiple nodes have same highest $R_j$}
    \STATE Select the highest-power node
\ENDIF
\STATE Proposer creates block and broadcasts to $\mathcal{H}$
\STATE Each node in $\mathcal{H}$ verifies block
\IF{$N_{approval}>N_{against}$}
    \STATE Add block to blockchain
\ELSE
    \STATE Discard block, select next highest $R_j$ as new proposer
\ENDIF

\end{algorithmic}
\end{algorithm}

\begin{equation}
\left\{
\begin{aligned}
b^{rec}_{x\to j}&=\frac{\sum_{x\in X}\bar{\omega}_{x\to j}b_{x\to j}}{\sum_{x\in X}\omega_{x\to j}}\\
d^{rec}_{x\to j}&=\frac{\sum_{x\in X}\bar{\omega}_{x\to j}d_{x\to j}}{\sum_{x\in X}\omega_{x\to j}}\\
u^{rec}_{x\to j}&=\frac{\sum_{x\in X}\bar{\omega}_{x\to j}u_{x\to j}}{\sum_{x\in X}\omega_{x\to j}}\end{aligned}\right.,\notag
\end{equation}
\begin{equation}
R^{rec}_{x\to j} = b^{rec}_{x\to j} + \gamma u^{rec}_{x\to j}
\label{eq:a18}
\end{equation}
 where $\bar{\omega}\in[0,1]$ is smaller the greater the difference between $\bar{\omega}$ and the direct reputation, and $x\in{X}$ is the set of vehicles that have interacted with $v_j$ or $r_j$. We set $\varphi$, $\psi\in[0,1],\varphi+\psi=1$, then, we can calculate the reputation value of $v_j$ or $r_j$ by the following equation:
\begin{equation}
R_{j}=\varphi R_{i\to j}+\psi R^{rec}_{x\to j},\label{eq:a19}
\end{equation}

\subsection{Reputation-based Blockchain Consensus Machine and Malicious Node Filtering System}

The blockchain stores the historical reputation vector $\mathcal{R}_i = \{R_i^1, R_i^2, \cdots, R_i^N\}$ for each node $i \in \mathcal{P}$, where $N$ is the number of historical records. After computing reputation values, we apply a Z-score-based filter to exclude malicious nodes from consensus and offloading. The historical reputation mean and standard deviation of each node are:

 
\begin{equation}
\bar{R}_{j}=\frac{\sum_{i=1}R_j^i}{N},\label{eq:a20}
\end{equation}

\begin{equation}
\sigma_j=\sqrt{\frac{\sum_{i=1}^N(R_j^i-\bar{R}_j)^2}{N}},\label{eq:a21}
\end{equation}

The system-wide threshold is the average standard deviation across all $M$ nodes:

\begin{equation}
\sigma=\frac{\sum_{j=1}\sigma_j}{M},\label{eq:a22}
\end{equation}

A node $j$ is admitted to the honest set $\mathcal{H}$ if and only if $|R_j - \bar{R}_j| \leq \mu\sigma$, where $\mu$ is a sensitivity constant.



For consensus, the node in $\mathcal{H}$ with maximal $R_j$ is elected as block proposer; ties are broken by computational capability. The proposer broadcasts the block to all nodes in $\mathcal{H}$ for validation. Upon receiving affirmative votes from a strict majority ($> 50\%$ ) of honest nodes, the block is appended to the chain; otherwise, it is discarded and the runner-up proposer is activated. A rotation mechanism ensures equitable proposal opportunity regardless of reputation disparity, preventing monopolization.

To minimize latency overhead, our lightweight consensus requires each node to perform single-round pairwise verification, eliminating the redundant validation inherent in DPoS. This reduces verification delay and bandwidth consumption, thereby improving system efficiency while preserving security guarantees. The complete procedure is given in Algorithm~\ref{alg:combined}, with corresponding security proofs deferred to supplementary materials.

\section{Lyapunov-based Design For DRL Co-offloading}\label{Se:5}


\subsection{Lyapunov Optimization Framework}
Direct minimization of task latency in P1 is unsuitable for Lyapunov optimization due to non-convexity and boundary operations. We introduce task computation rate $\hbar_i$ to reformulate P1 into equivalent Problem P2, maximizing long-term computation rate while minimizing energy and ensuring queue stability:


\begin{equation*}
\begin{alignedat}{3}
P2:\max &\quad \lim_{T \to \infty} \frac{1}{T}\sum_{t=1}^{T} \mathbb{E}[\hbar_i-e_i] \\
\text{subject to}& \quad \text{C1}\quad \text{C2}\quad \text{C3}\quad \text{C4}\quad \text{C5}\quad \text{C6}\quad\quad\quad\quad\quad\quad\quad\quad
\end{alignedat}
\end{equation*}

To apply Lyapunov optimization, we define the total system queue backlog as $Z(t) = \{Q_i^V(t),E_i^V(t),Q_s^R(t),E_s^R(t)\}$. The Lyapunov function $L(Z(t))$ and its conditional drift $\Delta L(Z(t))=\mathbb{E}(L(Z(t+1)-L(Z(t))|Z(t))$ are then introduced to transform P2 into a deterministic per-slot problem.



\begin{equation}
\begin{aligned}    
L(Z(t))=& \frac{1}{2}(\sum\nolimits_i^V{Q_i^V(t)}^2+\sum\nolimits_i^V{E_i^V(t)}^2 \\
& +\sum\nolimits_s^V{Q_s^R(t)}^2+\sum\nolimits_s^V{E_s^R(t)}^2),\\ \label{eq:a24}
\end{aligned}
\end{equation}

A Lyapunov function is a non‑negative scalar metric that increases monotonically with queue length; a smaller value indicates shorter queues and a more stable system. Lyapunov drift is a key measure of stability: negative drift tends to reduce queue lengths, while positive drift may lead to unbounded queue growth. Following Lyapunov optimization theory, the drift and penalty terms are combined to form the drift‑plus‑penalty expression:

\begin{equation}  
 \Upsilon(Z(t))\triangleq \Delta L(Z(t))+V\sum\nolimits_{i}\mathbb{E}\{(e_i-\hbar_i)|Z(t)\},\label{eq:a31}
\end{equation}
where $V$ controls the trade-off between utility and stability. For ease of calculation, we assume that $\rho_i^V(t)=A_i^V(t)-\frac{f_i^V(t)\xi_i^VD_i}{c_l}$,$y_i^V(t)=ve_i^V-vp_i^V$,$\rho_s^R(t)=A_i^R(t)-\sum_i^V\frac{f_i^R(t)\xi_i^RD_i}{c_l}$,$y_s^R(t)=ve_s^R-vp_s^R$. By minimizing Eq. \eqref{eq:a31}, P2 is transformed into the deterministic per-frame subproblem P3:


\begin{equation*}
\begin{alignedat}{3}
P3:\max &\quad V(\hbar_i-e_i)-\sum_i^VQ_i^V(t)\rho_i^V(t)-\sum_i^VE_i^V(t)y_i^V(t)\notag\\
&-\sum_s^RQ_s^R(t)\rho_s^R(t)+\sum_s^RE_s^R(t)y_s^R(t) \\
\text{subject to}& \quad \text{C1}\quad \text{C2}\quad \text{C3}\quad \text{C4}\quad \text{C5}\quad \text{C6}\quad\quad\quad\quad\quad\quad\quad\quad\\ 
\end{alignedat}
\end{equation*}

The detailed derivation from P2 to P3 is provided in the supplementary material. Since the partial offloading strategy causes the solution space to grow exponentially, traditional numerical methods are infeasible. We employ DDPG to efficiently solve P3.

\subsection{Lyapunov-based offloading for online DRL computation}
This section presents a joint Lyapunov and DDPG online offloading algorithm, as detailed in Algorithm \ref{algo2}. We utilize the MDP framework $\langle \mathcal{S}, \mathcal{A}, \mathcal{P}, \mathcal{R}, \gamma \rangle$ to formulate the task offloading problem, where $\mathcal{S}$ denotes the state space, $\mathcal{A}$ the action space, $\mathcal{P}$ the state transfer probability, $\mathcal{R}$ the reward function, and $\gamma$ the discount factor. In this approach, each terminal is regarded as an intelligent entity capable of evaluating the current state of the environment and making decisions about the optimal offloading action to be performed, with the goal of identifying a strategy that maximizes the expected cumulative reward. The system state, action space, and reward function are defined as follows:

\begin{algorithm}
\caption{DDPG-Based Algorithm for Queue Management}
\begin{algorithmic}[1]\label{algo2}
\REQUIRE State space $\mathcal{S}$,Replay memory $\mathcal{D}$, discount factor $\gamma$,  update steps $T$
\ENSURE Optimal policy $\mu^*(s)$
\STATE Initialize parameters of the network  with weights $\theta^\mu,\theta^Q,\theta^{\mu^\prime}\leftarrow\theta^\mu$,and$\quad\theta^{Q^\prime}\leftarrow\theta^Q$
\STATE Initialize replay buffer $\mathcal{D}$
\STATE Initialize noise process $\mathcal{N}$ for action exploration
\FOR{episode $= 1, 2, \dots, M$}
    \STATE Receive initial observation state $s_1$
    \FOR{$t = 1, T$}
        \STATE Select action $a_t = \mu(s_t|\theta^\mu)+ \mathcal{N}_t$ according to the current policy and exploration noise
        \STATE Execute action $a_t$ and observe reward $r_t$ and new state $s_{t+1}$
        \STATE Store transition $(s_t, a_t, r_t, s_{t+1})$ in $\mathcal{D}$
        \STATE Sample a random minibatch of $N$ transitions $(s_i, a_i, r_i, s_{i+1})$ from $\mathcal{D}$
        \STATE Set $y_i = r_i + \gamma Q'(s_{i+1}, \mu(s_{i+1}|\theta^{\mu'})|\theta^{Q'})$
        \STATE Update critic network by the loss in eq.~\eqref{eq:a28};
        \STATE Update the actor policy based on eq.~\eqref{eq:a29};
        \STATE Update the target networks:
        $$
        \theta^{Q'} \leftarrow \varrho \theta^Q + (1 - \varrho) \theta^{Q'}
        $$
        $$
        \theta^{\mu'} \leftarrow \varrho \theta^\mu + (1 - \varrho) \theta^{\mu'}
        $$
    \ENDFOR
\ENDFOR
\end{algorithmic}
\end{algorithm}

\begin{equation} 
    \begin{aligned}
     S(t)&=[A_i^V(t),e_i^V(t),A_s^R(t),e_s^R(t)],\\
     A(t)&=[f_i^V,\xi_i^V,f_s^R,\xi_s^R],\\
    R(t)&=V(\hbar_i-e_i)-\sum_i^VQ_i^V(t)\rho_i^V(t)\\
    \quad&-\sum_i^VE_i^V(t)y_i^V(t),
    \end{aligned}
\label{eq:a26}
\end{equation}

\begin{figure*}[t]
\centering 
\includegraphics[width=0.85\textwidth]{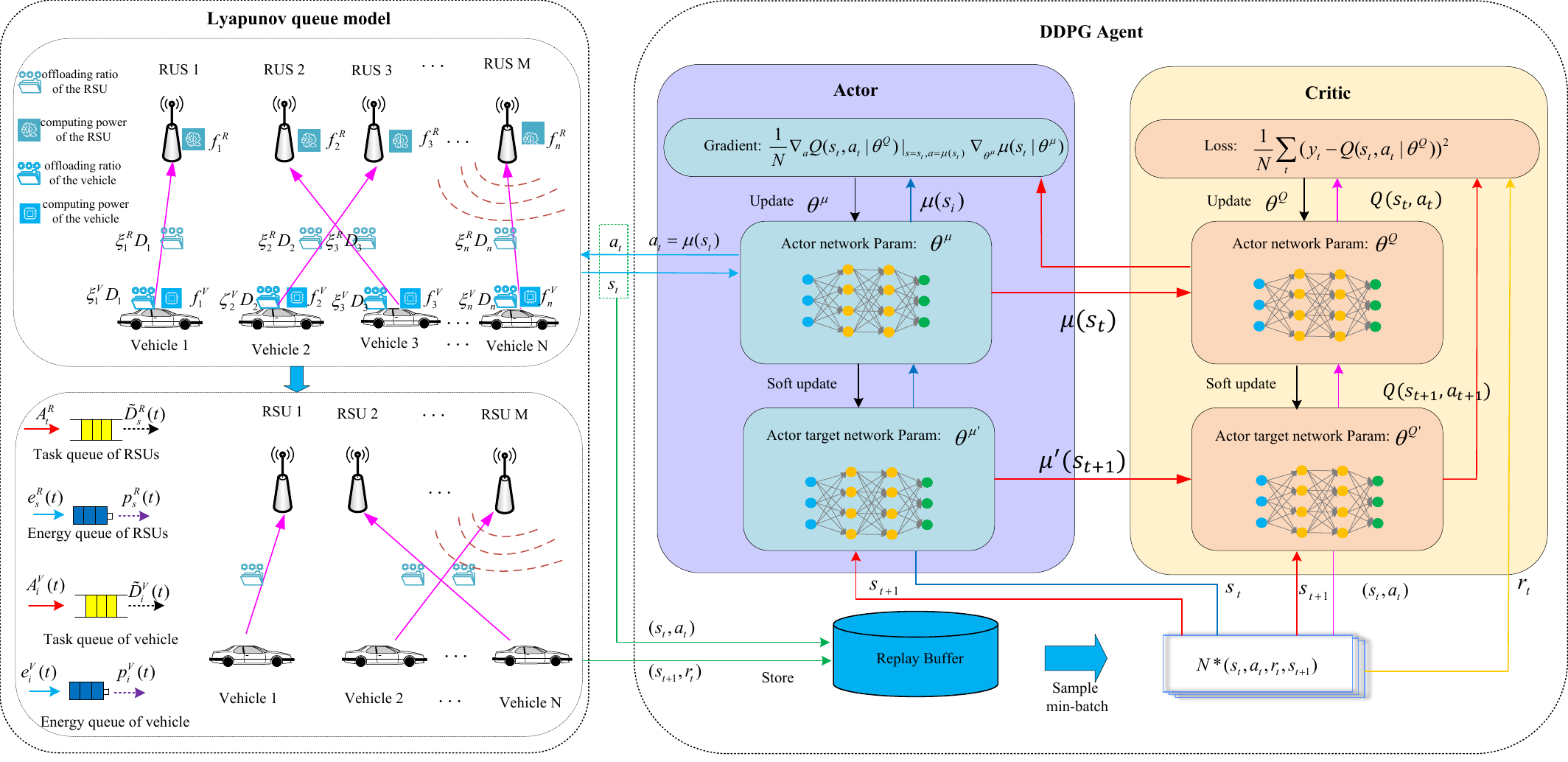} 
\caption{ Network structure.} 
\label{fig_3} 
\end{figure*}

As shown in Fig.~\ref{fig_3}, our solution comprises an actor network $\mu(\cdot|\theta^\mu)$, a critic network $Q(\cdot|\theta^Q)$, target networks $\mu'(\cdot|\theta^{\mu'})$ and $Q'(\cdot|\theta^{Q'})$, a replay buffer, and a Lyapunov queue module. At each time step, the agent generates action $a = \mu(s|\theta^\mu)$ based on the current state, executes it in the Lyapunov queue module to obtain a new task queue $Q_i$, energy queue $E_i$, new state $s'$, and reward $r$. The transition $(s, a, r, s')$ is stored in the replay buffer and subsequently sampled to update the critic and actor networks.

In order for the critic network to be able to accurately estimate the expected payoffs for a given state and action, we can use the following objective to update the critic network so that the predicted value of the critic network is close to the actual value:
\begin{equation}
    y_i=r_i+\gamma Q^\prime(s_{i+1},\mu(s_{i+1}|\theta^{\mu^\prime})|\theta^{Q^\prime}),\label{eq:a27}
\end{equation}

The loss function $L(\theta^Q)$ of the critic network can be defined as:
\begin{equation}
    L(\theta^Q)=\frac{1}{N}\sum_i(y_i-Q(s_i,a_i|\theta^Q))^2,\label{eq:a28}
\end{equation} 

By minimizing the loss function $L(\theta^Q)$, updates can be made to the parameters of the critic network, represented by the variable $\theta^Q$.


The objective is to have the actor network generate actions that maximize the critic network's value estimates. Consequently, the actor network is updated by maximizing the value of equation \eqref{eq:a29}.
\begin{equation}
\nabla_{\theta^\mu}J\approx\frac{1}{N}\nabla_aQ(s,a|\theta^Q)|_{s=s_i,a=\mu(s_i)}\nabla_{\theta^\mu}\mu(s|\theta^\mu),
 \label{eq:a29}
\end{equation}

The parameters of the target network are implemented by soft updates, which entail updating a limited portion of the target network parameters at each step, rather than copying the parameters of the primary network directly.
\begin{align}    
\theta^{Q^\prime}&=\varrho\theta^Q+(1-\varrho)\theta^{Q^\prime},\notag\\
\theta^{\mu^\prime}&=\varrho\theta^\mu+(1-\varrho)\theta^{\mu^\prime},
\label{eq:a30}
\end{align}

The algorithm learns through continuous interaction and adaptation until convergence or a predetermined number of training rounds. At each time step, a novel action is generated, combined with Lyapunov optimization theory to obtain rewards and new states based on current queue lengths and task arrivals. These experiences facilitate updates to the network, enabling dynamic policy adjustment to maximize computation rate and minimize energy consumption while maintaining queue stability. The complete procedure is summarized in Algorithm \ref{algo2}. Computational complexity analyses of the algorithm are presented in the supplementary material.

\section{Simulation Results and Analysis}\label{Se:6}
\begin{figure}[htbp]
    \centering
    \includegraphics[width=0.85\linewidth]{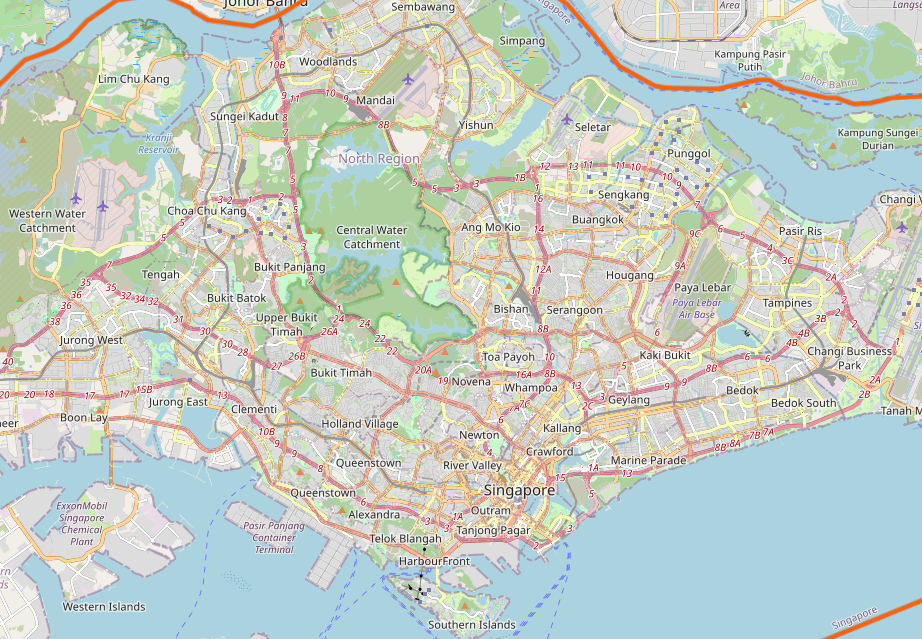}
    \caption{Singapore road network}
    \label{fig_map}
\end{figure}

This section evaluates the proposed SSTO scheme via simulation experiments under diverse parameter settings, with comparative analysis against baseline offloading strategies. All computations were implemented in PyTorch. Extended experiments—including hyperparameter sensitivity analysis, scalability tests under varying RSU configurations, and detailed attack scenario evaluations—appear in the supplementary materials.

\subsection{Parameter Settings}

To ensure realism, we employed the Singapore LTA Traffic Count dataset\footnote{https://datamall.lta.gov.sg/content/datamall/en/static-data.html} for vehicle arrival and mobility modeling. This dataset provides classified vehicle flow information at 15-minute granularity for each turning movement at road intersections across Singapore, enabling fine-grained characterization of vehicular traffic patterns. Fig.~\ref{fig_map} illustrates the geographic distribution of monitored intersections. Based on this dataset, we extract vehicle arrival rates and mobility traces to construct the VEC simulation environment, wherein vehicles offload computation tasks to RSUs during traversal. Table~\ref{tab_3} summarizes the remaining system parameters.

\begin{table}
\caption{Environment Parameters}
\begin{center}
\begin{tabular}{@{}p{6cm}p{2cm}@{}}
\toprule
\textbf{Parameters of System Model} & \textbf{Value} \\ \midrule
Number of RSUs & [6,10]\\
Moving speed of vehicles & [10,20] m/s\\
Requested task size $D_i$ & [0.01,5] MB\\
CPU cycles for processing 1-bit data $c_k$ & 500cycles/bit\\
Deadline of task $t_i^{max}$ & [5, 10] s\\
The power of the vehicle $P_{max}^V$ & 0.9 W\\
The transmission power of the vehicle $P_{max}$ & 1.2 W\\
The  power of the RSUs $P_{max}^R$ & 2 W\\
The computing frequency of the vehicles $f_{max}^V$ & 500 MHz\\
The computing frequency of the RSUs $f_{max}^R$ & 3 GHz\\
communication range RSUs & 500 m \\
communications bandwidth  & 20 MHz\\
Additive white Gaussian noise $\sigma^2_{i,s}$ & 
-90 dBm\\
discount factor $\gamma$ & 0.99\\
actor network learning rates & 1e-3\\
critic network learning rates & 1e-4\\
soft update parameter $\varrho$ & 1e-2\\
\bottomrule
\end{tabular}
\label{tab_3}
\end{center}
\end{table}

\subsection{Analysis of node filtering based on lightweight blockchain}
As outlined in Section \ref{Se:4}, we implemented a reputation-based node evaluation mechanism. To validate this approach, we conducted simulations tracking reputation changes and consensus performance under various conditions.

\begin{figure}[htbp]
    \centering
    \subfloat[]{\includegraphics[width=0.23\textwidth]{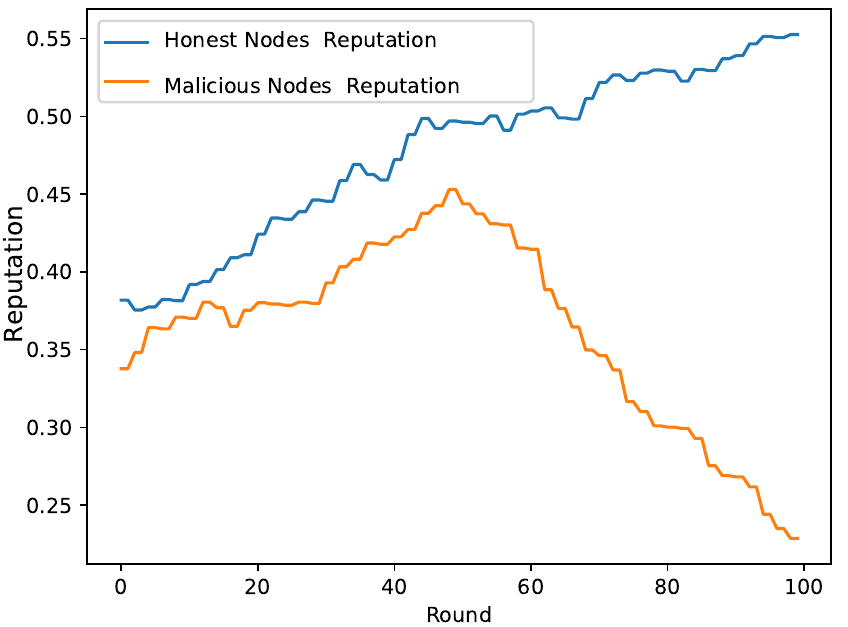}\label{fig_4a}}
    \hfill
    \subfloat[]{\includegraphics[width=0.24\textwidth]{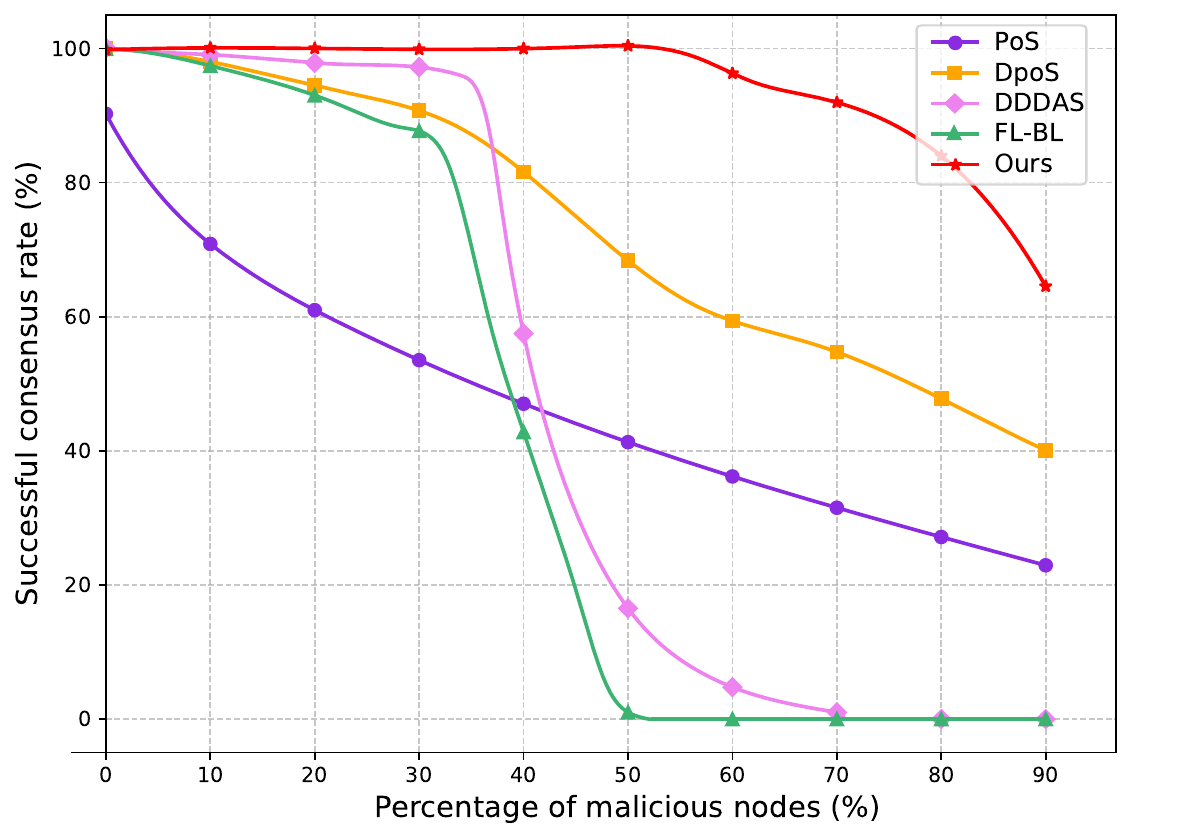}\label{fig_4b}}
    \caption{Comparison of reputation values and consensus time. (a) Reputation values of node. (b) Effect of percentage of malicious nodes on successful consensus rate(Number of nodes set to 1000).}
    \label{fig_4}
\end{figure}

Fig.~\ref{fig_4a} illustrates reputation evolution over 100 consensus rounds. Initially, both honest and malicious nodes exhibited increasing reputation values since all nodes behaved honestly. At round 50, malicious nodes began exhibiting dishonest behaviors, causing their reputation values to decline steadily while honest nodes continued gaining reputation. This divergence demonstrates that our system effectively detects and penalizes malicious behavior patterns. Fig.~\ref{fig_4b} compares the successful consensus rates of different algorithms as the percentage of malicious nodes increases. Our proposed algorithm maintains consistently higher consensus success rates compared to traditional approaches. The graph clearly shows that both FL-BL (Similar to \cite{10681200}, using blockchain-based federated learning) and DDDAS (Self-adaptive Blockchain\cite{diamantopoulos2023symbchainsim}) experience complete failure at moderate levels of malicious participation, while PoS and DPoS show gradual performance degradation. These results confirm that our reputation mechanism effectively identifies malicious behavior while maintaining consensus stability even in challenging network conditions, substantially outperforming alternative approaches.

\begin{figure}
    \centering
    \subfloat[]{\includegraphics[width=0.24\textwidth]{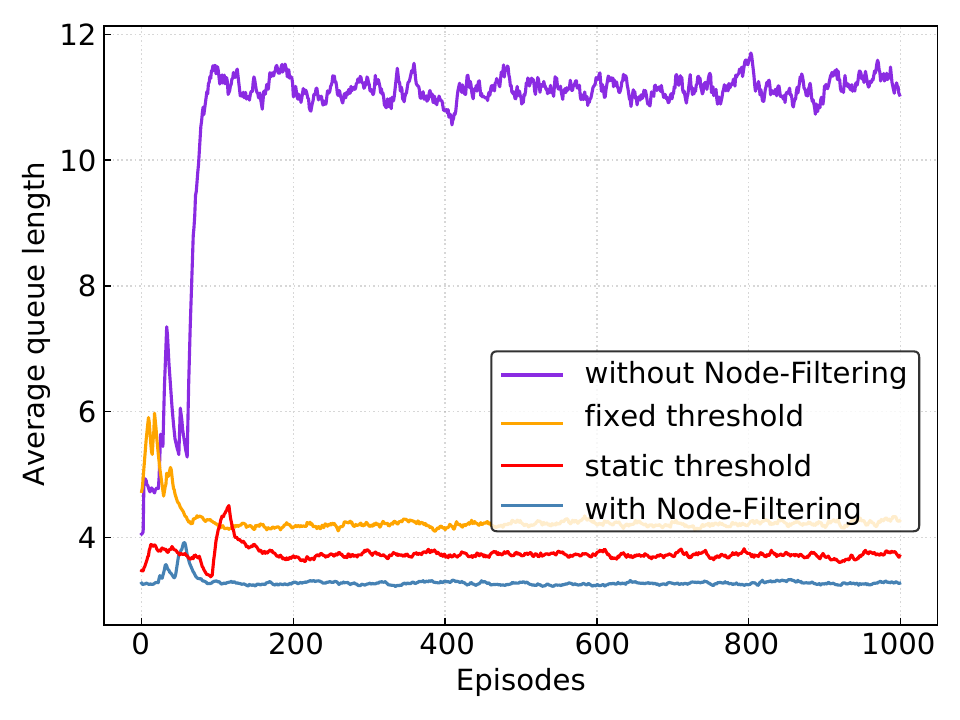}\label{fig_5a}}
    \hfill
    \subfloat[]{\includegraphics[width=0.24\textwidth]{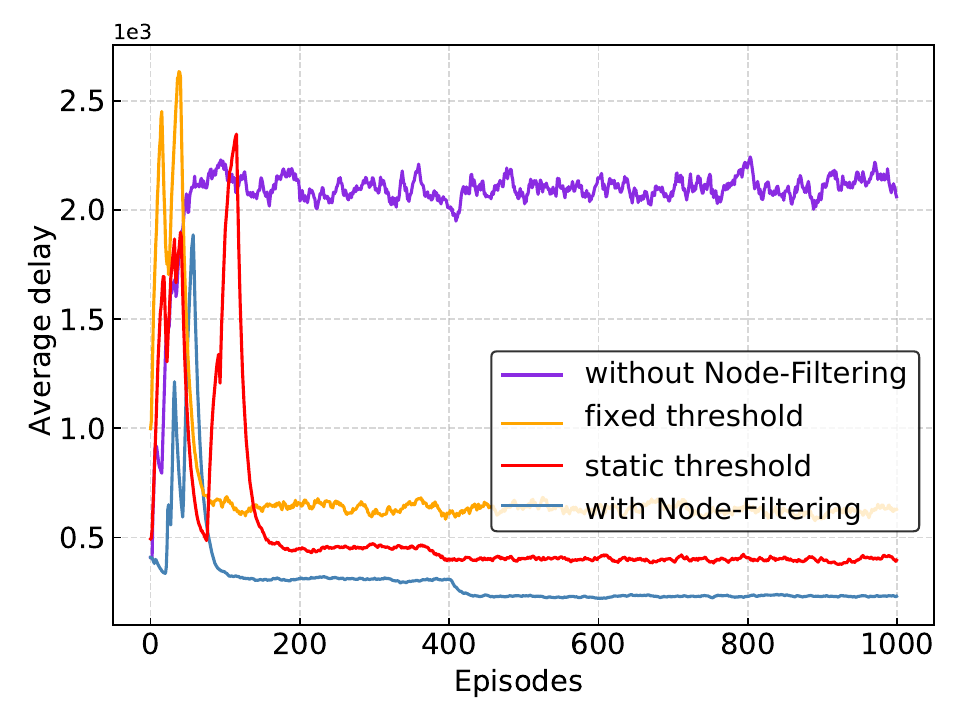}\label{fig_5b}}
    \hfill
    \subfloat[]{\includegraphics[width=0.24\textwidth]{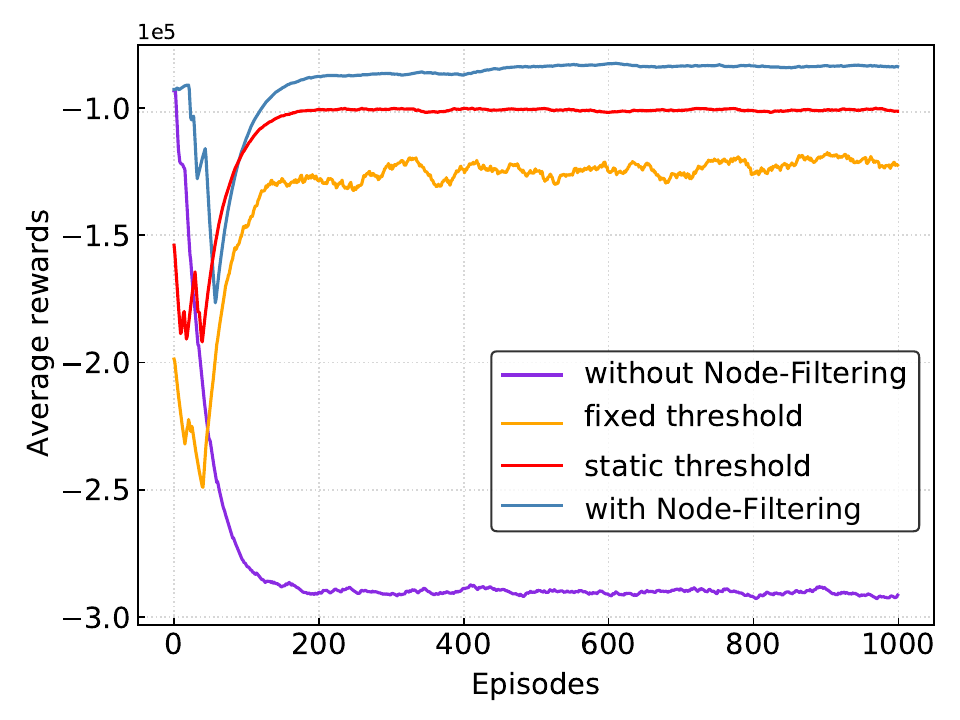}\label{fig_5c}}
    \hfill
    \subfloat[]{\includegraphics[width=0.24\textwidth]{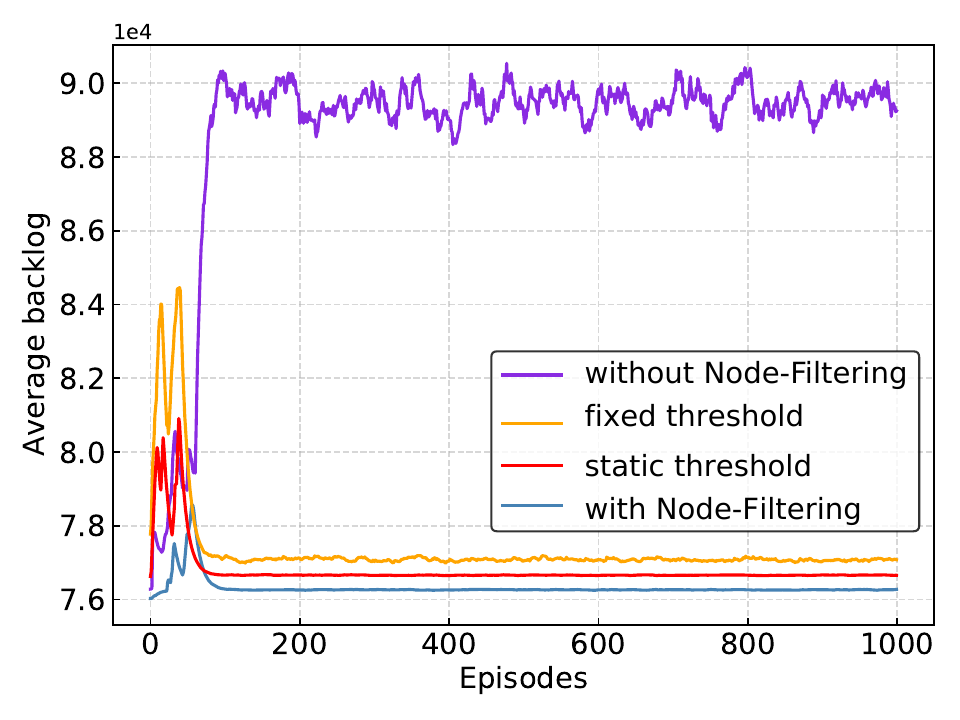}\label{fig_5d}}
    \caption{Impact of malicious nodes and filtering mechanisms on the system. (a) average queue length. (b) average delays. (c) average rewards. (d) average backlogs. }
    \label{fig_5}
\end{figure}

Fig.~\ref{fig_5} demonstrates the effectiveness of the filtering mechanism. The results show that compared to fixed thresholds ($|R_j-R_0|<0.2\bar{R_0}$, $\bar{R_0}$ is the average of initial reputations) and static thresholds (threshold interval [0.5,0.95]), while they perform well in terms of processing latency, system rewards, and backlog management, they sacrifice a significant amount of throughput with a significantly lower completion rate. This suggests that these thresholding strategies are overly conservative. In addition, processing latency and task backlogs are significantly reduced when filtering is implemented, while these metrics deteriorate significantly when filtering is not implemented. The filtering mechanism effectively reduces delays and backlogs caused by malicious behavior, ensuring more efficient and reliable system operation.

To evaluate the scheme’s resilience against intelligent attacks, we consider four typical adversarial behaviors targeting the reputation mechanism:

\begin{itemize}
    \item Hypocrisy Attack: Malicious nodes behave honestly for an extended period to build a high reputation, then launch attacks once the threshold is reached.
    \item Collusion Attack: Malicious nodes exchange positive reviews among themselves and defame honest nodes, distorting reputation distribution.
    \item Swaying Attack: Nodes dynamically adjust their behavior to keep reputation near the filtering threshold, evading Z-score detection.
    \item Sybil Attack: Malicious nodes create multiple fake identities to spread malicious activity and consume resources simultaneously.
\end{itemize}

\begin{figure}
    \centering
    \subfloat[]{\includegraphics[width=0.24\textwidth]{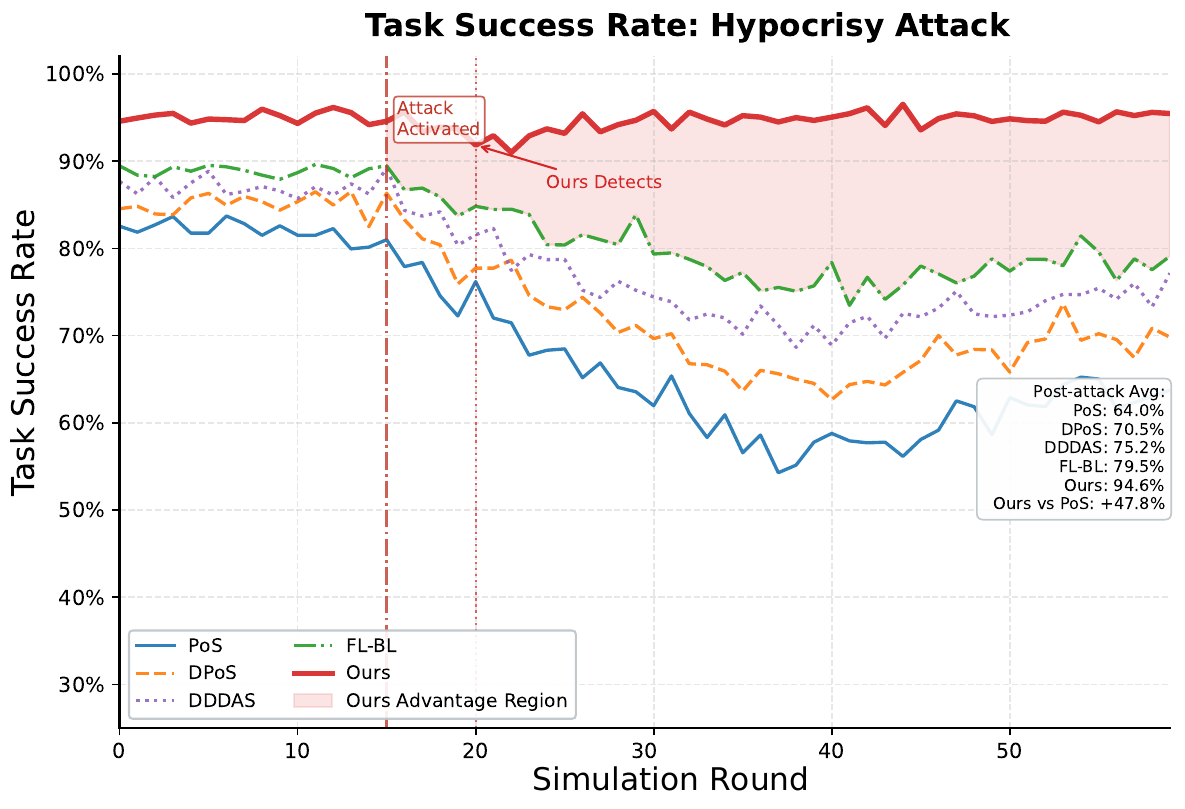}\label{fig_hyp}}
    \hfill
    \subfloat[]{\includegraphics[width=0.24\textwidth]{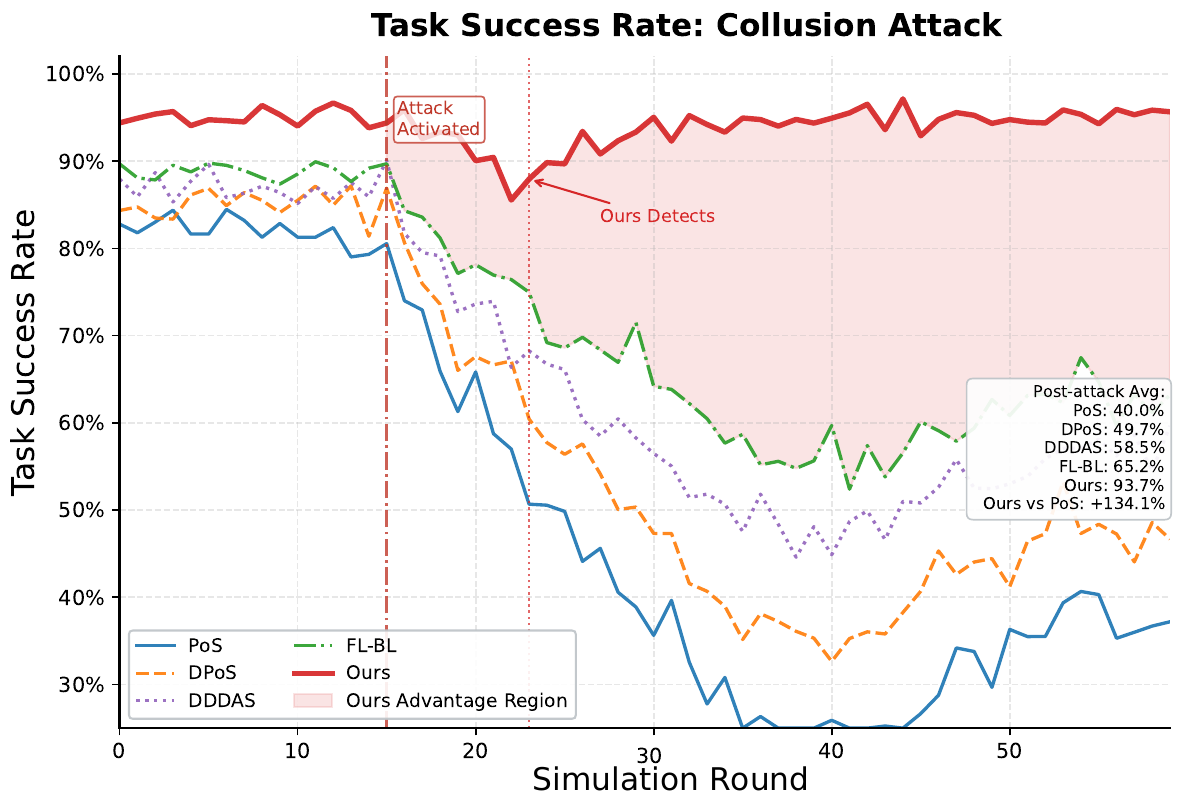}\label{fig_coll}}
    \hfill
    \subfloat[]{\includegraphics[width=0.24\textwidth]{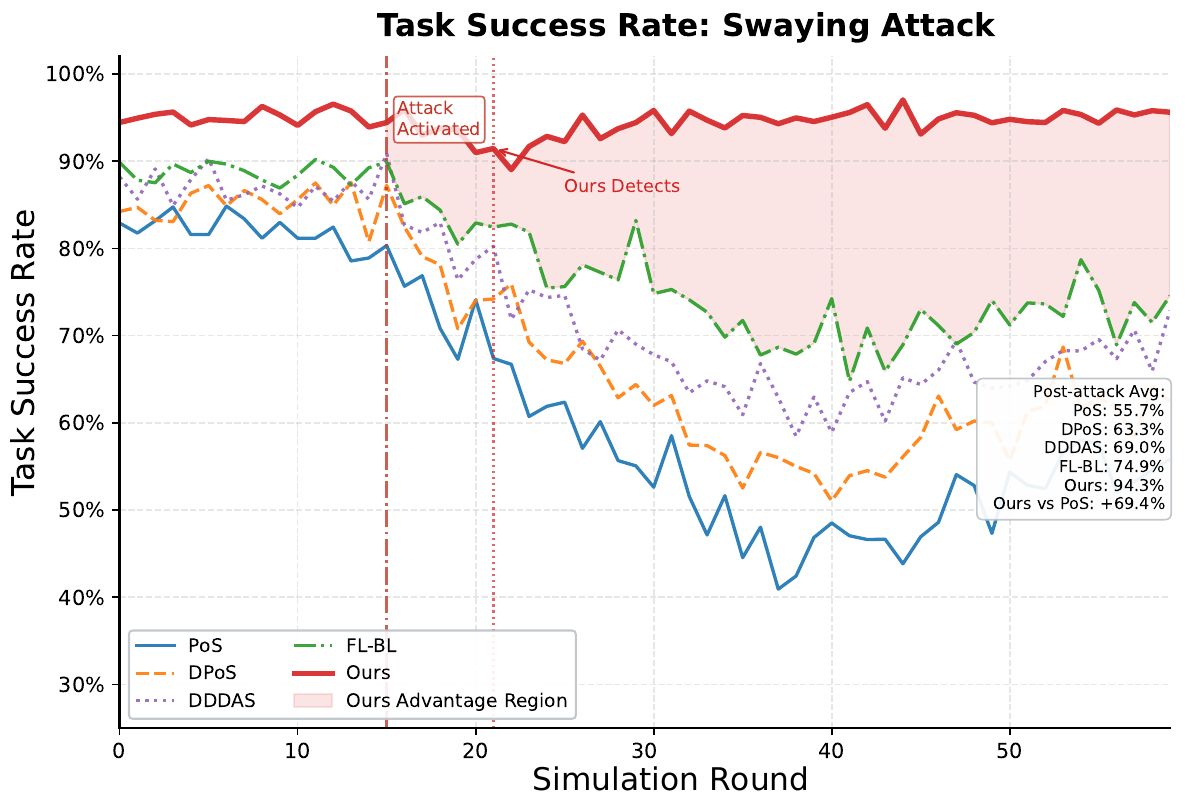}\label{fig_sway}}
    \hfill
    \subfloat[]{\includegraphics[width=0.24\textwidth]{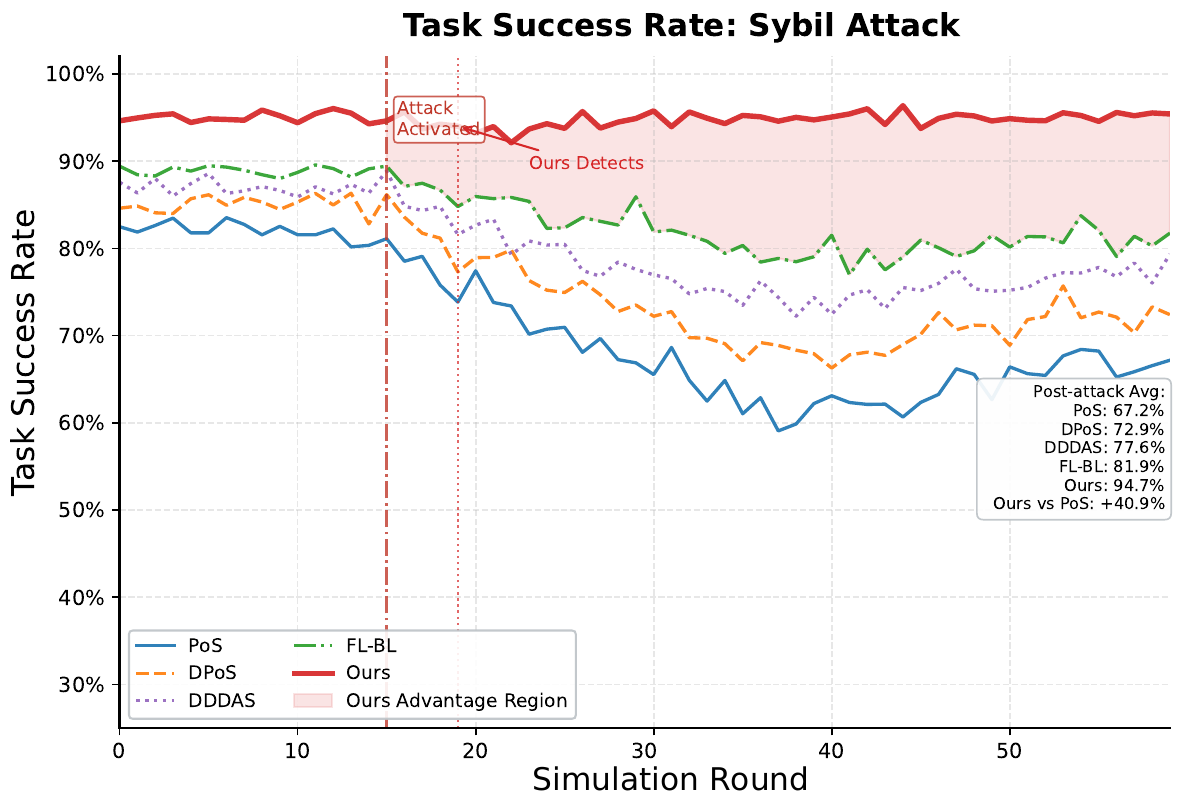}\label{fig_syb}}
    \caption{Performance under different levels of aggressiveness. (a) Hypocrisy Attack. (b) Collusion Attack. (c) Swaying Attack. (d) Sybil Attack. }
    \label{fig_duikang}
\end{figure}

Fig.~\ref{fig_duikang} evaluates the mission success rates of SSTO and the baseline scheme under four intelligent attack strategies and at different attack intensities.  Across all scenarios, SSTO consistently achieves the highest task success rate, and the performance gap over baselines widens as aggressiveness increases. This robustness is attributed to the Z-score-based reputation filtering mechanism, which detects both abrupt behavioural anomalies and gradual distributional distortions in a unified framework, effectively excluding malicious nodes before they inflict sustained damage on the offloading process.

\subsection{Performance comparison}
In order to ascertain the efficacy of the proposed offloading algorithms, we implemented a series of offloading decision algorithms within the same VEC environment for comparison.
\begin{itemize}
    \item Shortest Queue(LQ): The offloading tasks are executed on the node with the shortest queue length.
    \item Greedy: A heuristic strategy that selects the action with the largest immediate gain based on the current state.
    \item DQN\cite{mnih2013playing}: The algorithm employs a combination of deep learning and Q-learning techniques, using neural networks to learn Q-value functions.
    \item PPO\cite{schulman2017proximal}: It is a simple and efficient online reinforcement learning algorithm that has demonstrated the capacity to achieve favorable task performance across a diverse range of tasks.
    \item SAC\cite{haarnoja2018soft}: SAC employs an off-policy algorithm in conjunction with a policy gradient and a value function, with the objective of enhancing policy diversity by maximizing entropy. This approach facilitates more effective exploration of the environment and more efficient learning.
\end{itemize}

\begin{figure}[!t]
    \centering
    \subfloat[]{\includegraphics[width=0.24\textwidth]{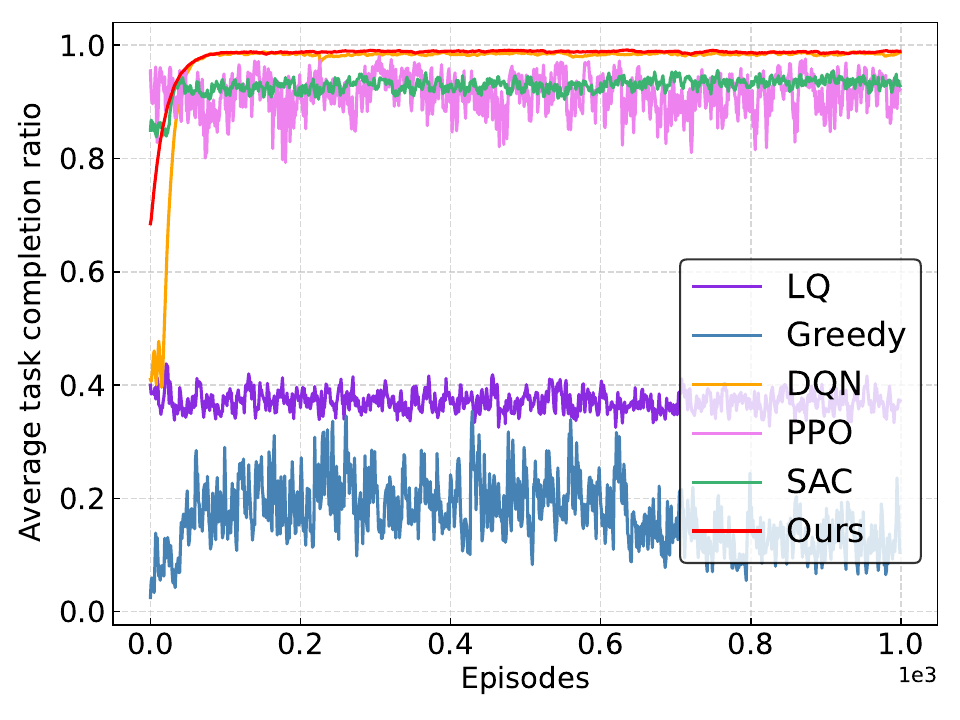}\label{fig_7a}}
    \hfill
    \subfloat[]{\includegraphics[width=0.24\textwidth]{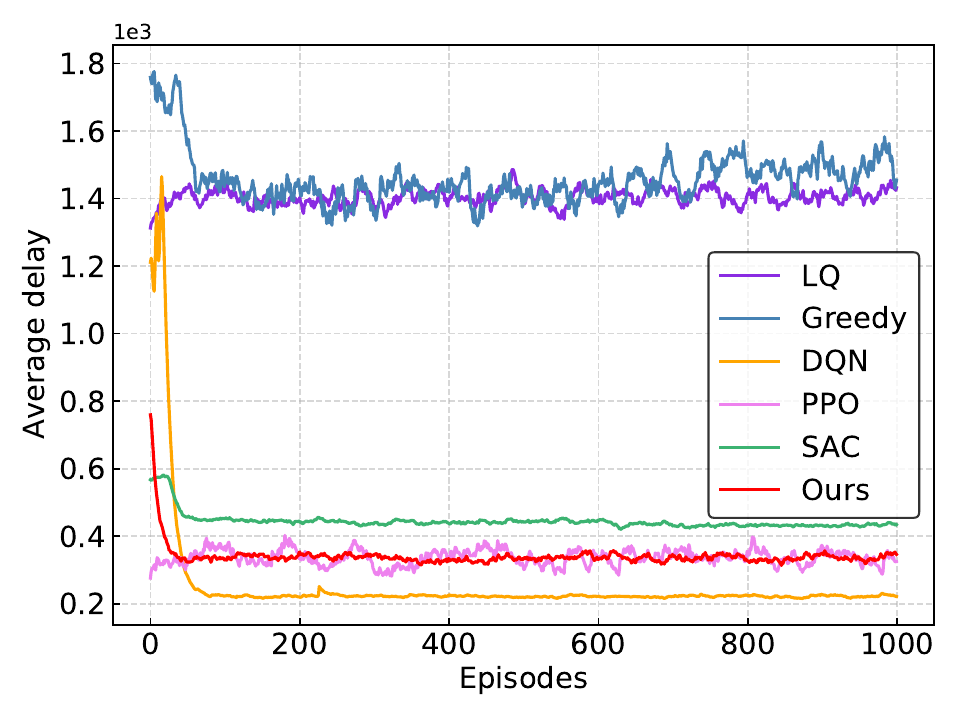}\label{fig_7b}}
    \hfill
    \subfloat[]{\includegraphics[width=0.24\textwidth]{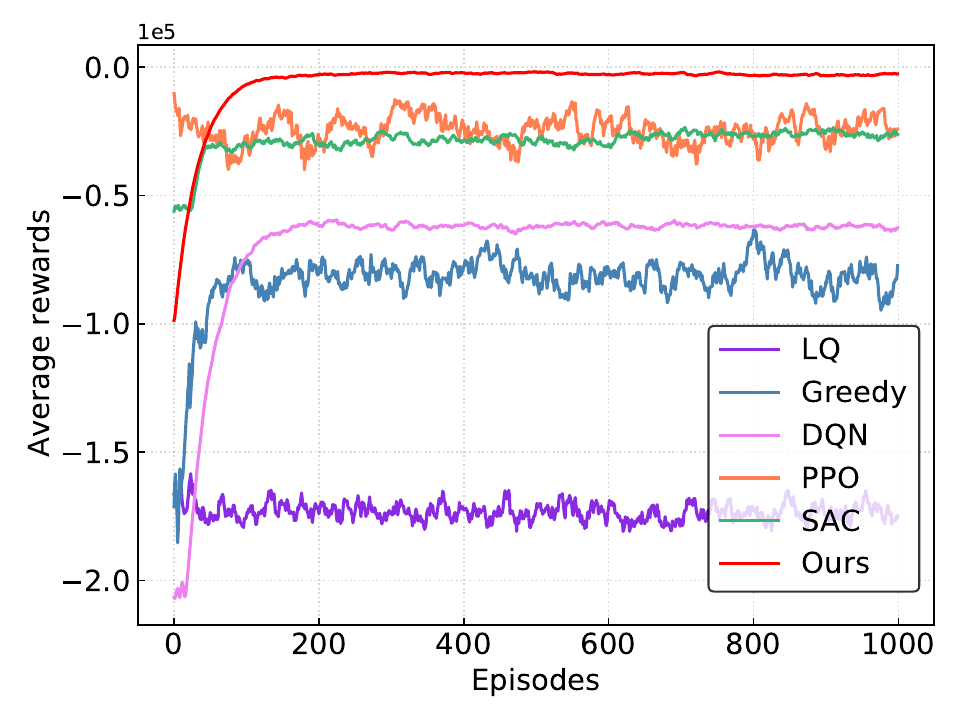}\label{fig_7c}}
    \hfill
    \subfloat[]{\includegraphics[width=0.24\textwidth]{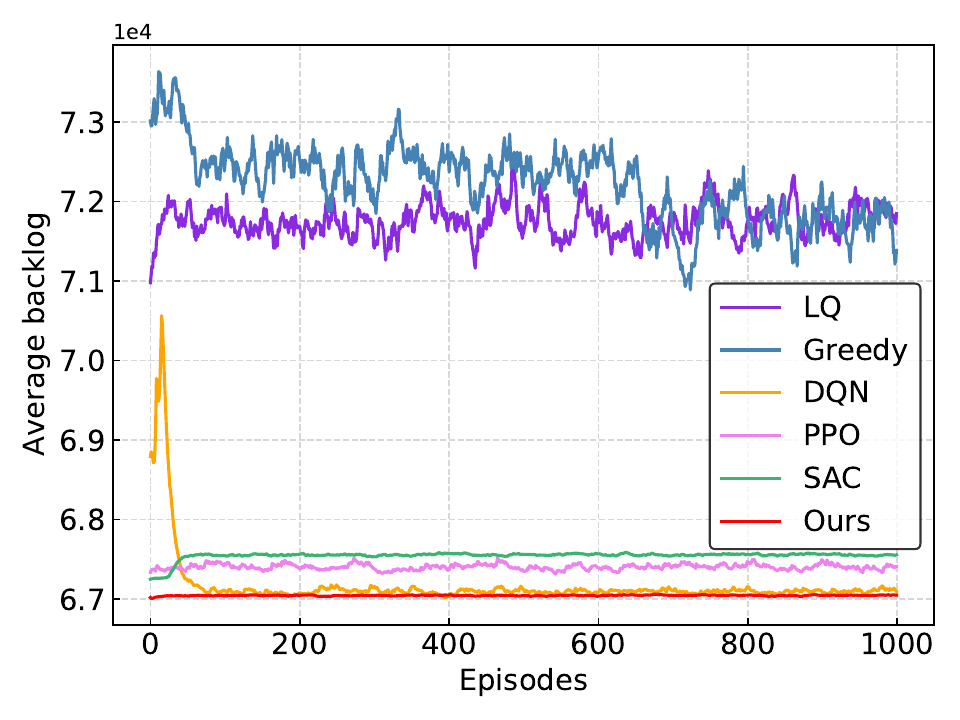}\label{fig_7d}}
    \caption{Performance on different algorithms. (a) Average completion ratio. (b) Average delays. (c) Average rewards. (d) Average backlogs.}
    \label{fig_7}
\end{figure}

Fig.~\ref{fig_7} compares the training performance of SSTO with that of the baseline algorithms. SSTO achieved the best or second-best performance across all metrics: a task completion rate of 98\% (3\% higher than PPO and 63\% higher than LQ), the lowest average latency (tied with PPO and approximately one-fifth that of LQ), the highest reward value, and the lowest queue backlog (tied with PPO). This demonstrates that SSTO’s Lyapunov-DDPG optimisation mechanism, combined with reputation filtering, is capable of achieving efficient and stable task offloading decisions in dynamic V2X environments.

\begin{table}[htbp]
\begin{center}
\caption{Performance with different scenarios}
\resizebox{\columnwidth}{!}{ 
\begin{tabular}{c c c c c c} 
\toprule
{Scenario} & {Algorithm} & { Delay (ms)} & { Reward } & {Backlog} & {Queue Length} \\
\midrule
           & LQ         & 72.52    & -16732   & 68921       & 6.31        \\
           & Greedy     & 69.42    & -14562   & 61545       & 5.74          \\
           & DQN        & 57.58    & -13435   & 56465       & 5.03          \\
Crossroad   & PPO        & 49.36    & -11452   & 54622       & 4.24         \\
           & SAC        & 47.33    & -10361   & 53345       & 4.15          \\
           & Ours       & \textbf{43.81}    & \textbf{-9241}   & \textbf{50347}       & \textbf{3.73}          \\
\midrule
           & LQ         & 64.55    & -13812   & 60411       & 5.51        \\
           & Greedy     & 58.34    & -13451   & 56481       & 4.91          \\
           & DQN        & 49.23    & -11532   & 54476       & 4.33          \\
On-ramp    & PPO        & 42.45    & -9361   & 52482       & 3.94          \\
           & SAC        & 41.57    & -9036   & 49874       & 3.81         \\
           & Ours       & \textbf{40.67}    & \textbf{-8931}   & \textbf{48036}       & \textbf{3.62}          \\
\midrule
           & LQ         & 62.27    & -14352   & 62562      & 5.22        \\
           & Greedy     & 56.62    & -13524   & 58121      & 4.62          \\
           & DQN        & 48.38    & -11521   & 51284      & 4.21        \\
Roundabout  & PPO        & 45.42    & -10562   & 51856      & 4.33          \\
           & SAC        & 41.46    & -9347    & 49268      & 3.91          \\
           & Ours       & \textbf{38.61}    & \textbf{-8645}    & \textbf{48471}      & \textbf{3.61}       \\  
\bottomrule
\end{tabular}
}
\label{vehicles_number}
\end{center}
\end{table}

Table~\ref{vehicles_number} compares SSTO with five baselines across three VEC scenarios. SSTO consistently achieves the lowest delay and the highest cumulative reward in all cases. Compared to the second-best baseline (SAC), SSTO reduces delay by 7.4\% in the Crossroad scenario and by 2.4\% in the On-ramp scenario. Queue length and backlog metrics further confirm that SSTO maintains superior long-term stability. Notably, the performance gap between SSTO and DRL-based baselines narrows in the On-ramp scenario due to higher vehicle density, yet SSTO still attains the best overall trade-off across all metrics.

\begin{figure}
    \centering
    \subfloat[]{\includegraphics[width=0.24\textwidth]{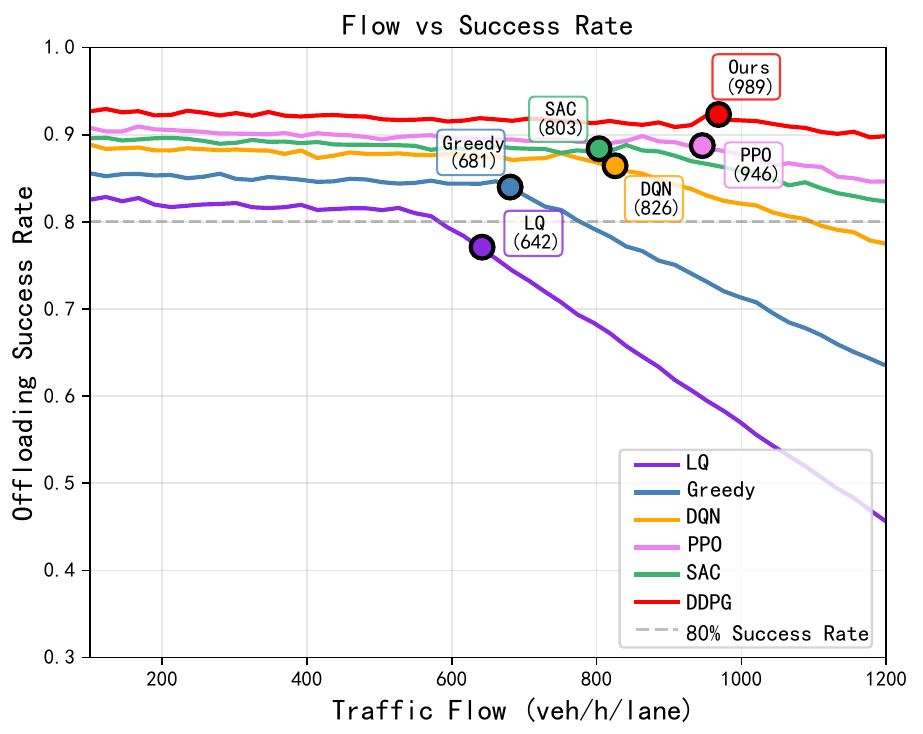}\label{fig_changjin_a}}
    \hfill
    \subfloat[]{\includegraphics[width=0.24\textwidth]{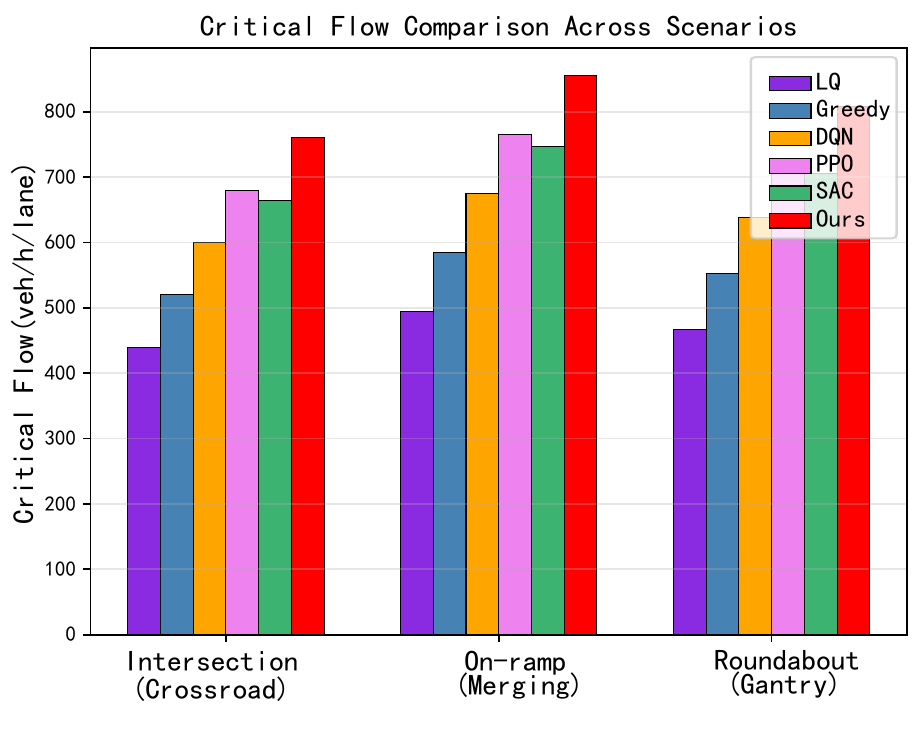}\label{fig_changjin_b}}
    \caption{(a) Maximum Traffic Volume for Different Algorithms. (b) Maximum traffic volume for different scenarios. }
    \label{fig_changjin}
\end{figure}


Fig.~\ref{fig_changjin} illustrates the scalability and critical flow performance of SSTO compared to baseline schemes. Fig.~\ref{fig_changjin_a} shows the offloading success rate as traffic flow increases from 200 to 1200 veh/h/lane. SSTO maintains the highest success rate across the entire range, exceeding the 80\% threshold even at 1000 veh/h/lane. In contrast, LQ degrades rapidly beyond 600 veh/h/lane, while Greedy and DQN exhibit moderate decline. The DRL-based baselines     perform comparably to SSTO at lower flows but diverge as congestion intensifies.

Fig.~\ref{fig_changjin_b} presents the critical flow—the maximum sustainable traffic rate while maintaining 80\% success rate—across three scenarios. SSTO achieves the highest critical flow in all cases: 850 veh/h/lane at Intersection, 820 veh/h/lane at On-ramp, and 700 veh/h/lane at Roundabout. The On-ramp scenario shows the largest performance gap, where SSTO outperforms the second-best SAC by 10.8\%, reflecting its superior handling of merging traffic dynamics. These results demonstrate that SSTO's integration of Lyapunov stability constraints with DDPG enables robust performance scaling under increasing vehicular density.

\begin{figure}
    \centering
    \subfloat[]{\includegraphics[width=0.24\textwidth]{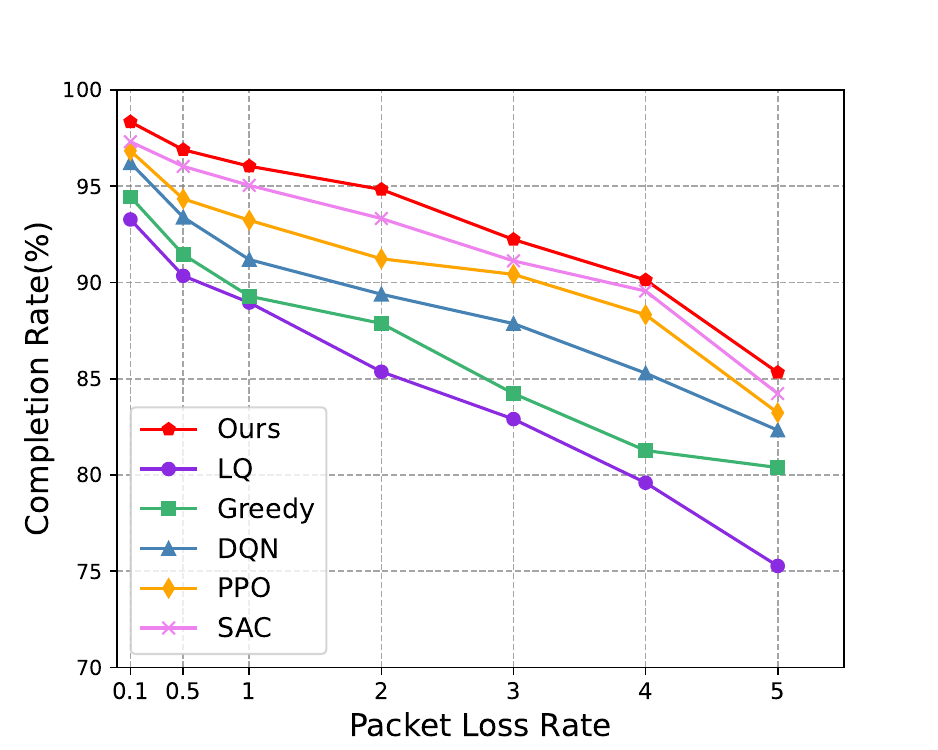}\label{fig_packet_loss_a}}
    \hfill
    \subfloat[]{\includegraphics[width=0.24\textwidth]{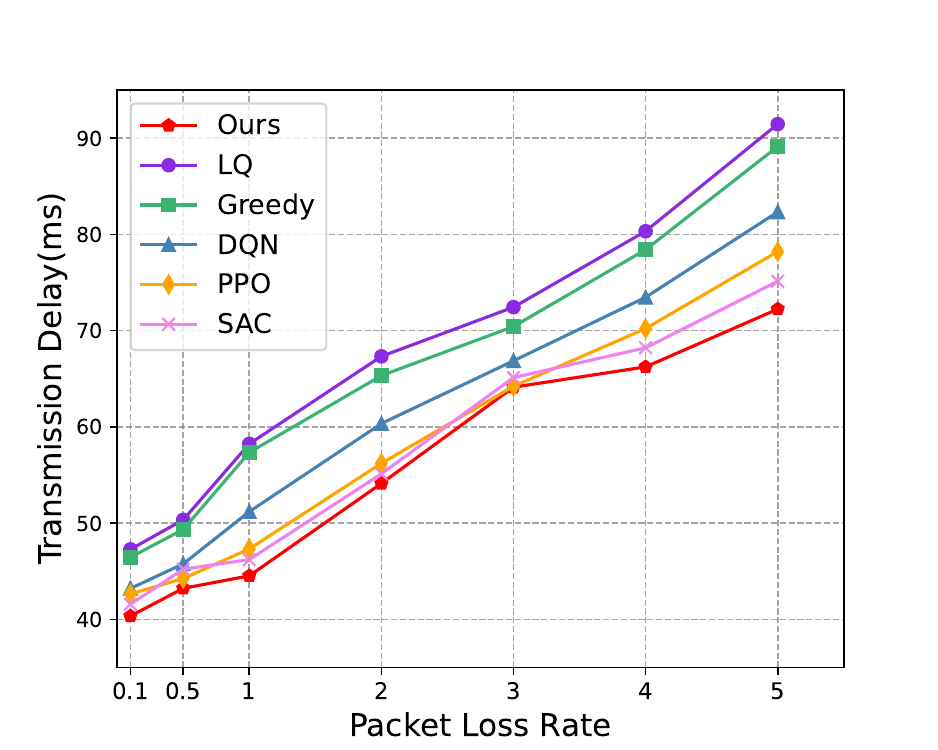}\label{fig_packet_loss_b}}
    \caption{The impact of packet loss on performance. (a) Average completion ratio. (b) Average delays. }
    \label{fig_packet_loss}
\end{figure}

\begin{figure}
    \centering
    \subfloat[]{\includegraphics[width=0.24\textwidth]{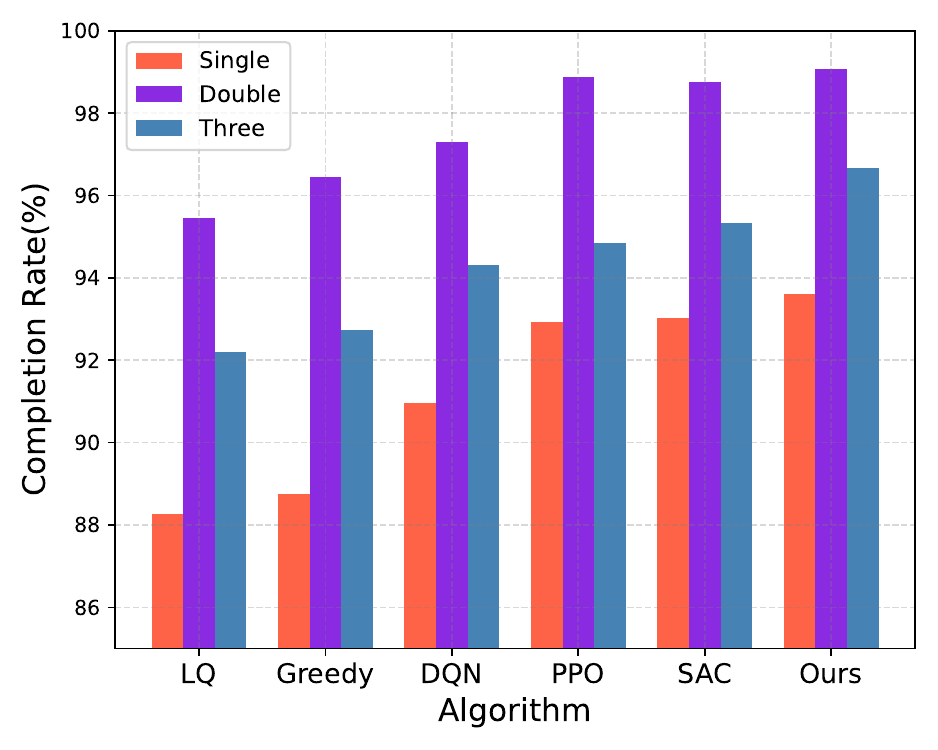}\label{fig_duotiao_a}}
    \hfill
    \subfloat[]{\includegraphics[width=0.24\textwidth]{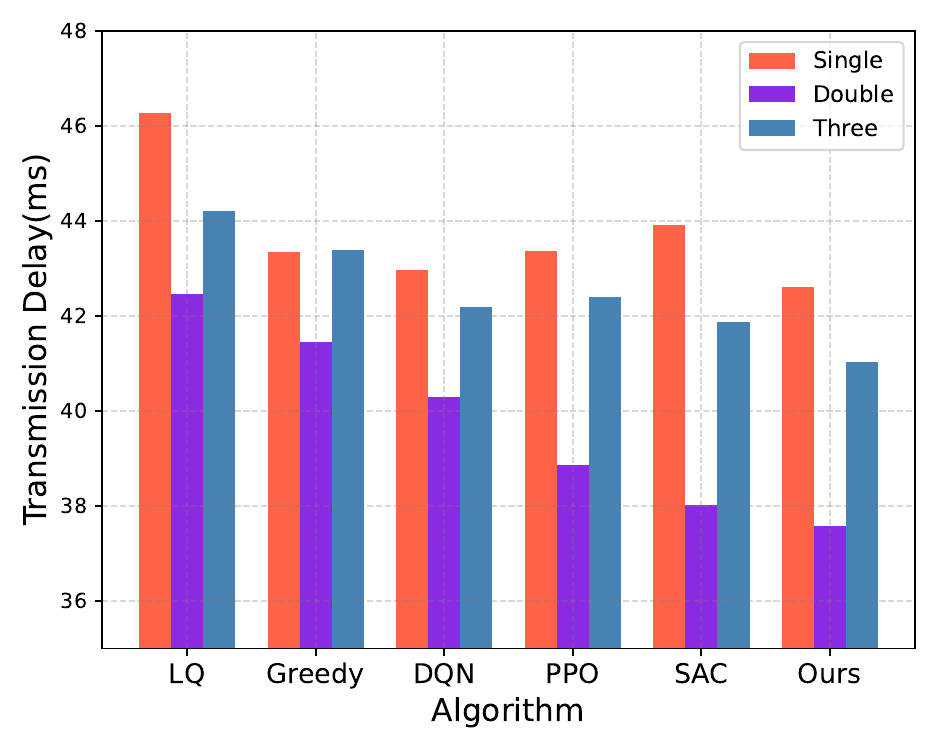}\label{fig_duotiao_b}}
    \caption{The impact of multi-hop transmission. (a) Average completion ratio. (b) Average transmission delay. }
    \label{fig_duotiao}
\end{figure}

Fig.~\ref{fig_packet_loss} and Fig.~\ref{fig_duotiao} evaluate SSTO's robustness under challenging network conditions. Fig.~\ref{fig_packet_loss} shows that as the packet loss rate increases from 0.1\% to 5\%, SSTO maintains the highest task completion rate and the lowest transmission delay among all compared schemes. Fig. ~\ref{fig_duotiao} further demonstrates that under multi-hop transmission scenarios (single, double, and three hops), SSTO consistently achieves superior completion rates with minimal delay overhead. These results collectively validate that the Lyapunov-based stability mechanism enables SSTO to sustain reliable task offloading in both lossy and multi-hop network environments.


\begin{figure}
    \centering
    \subfloat[]{\includegraphics[width=0.24\textwidth]{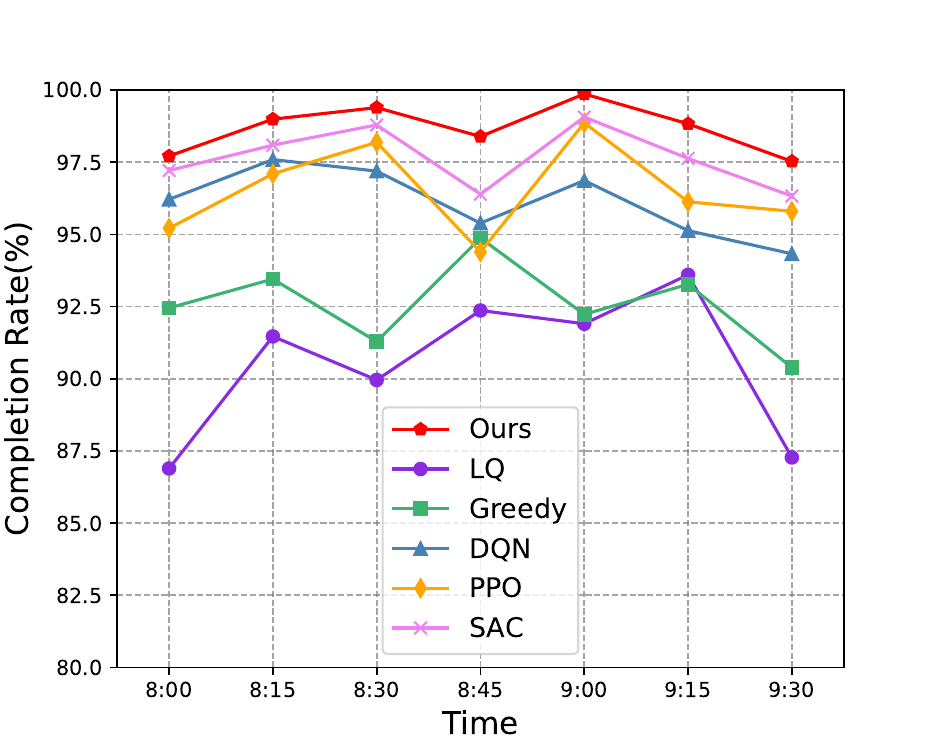}\label{fig_time_a}}
    \hfill
    \subfloat[]{\includegraphics[width=0.24\textwidth]{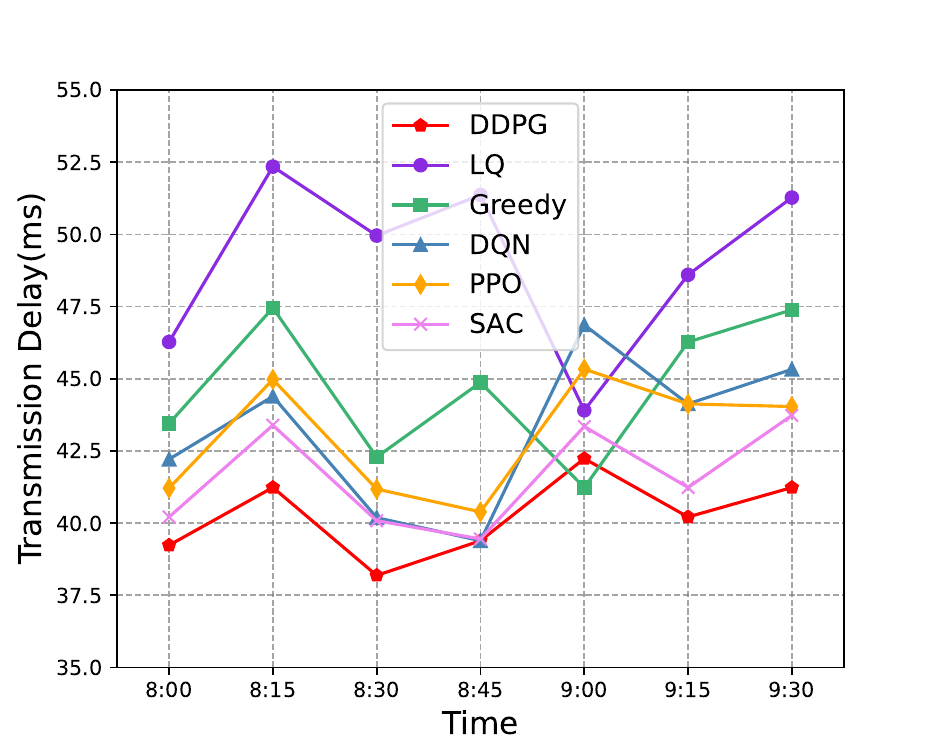}\label{fig_time_b}}
    \caption{The impact of long-term operation on performance. (a) Average completion ratio. (b) Average delays. }
    \label{fig_time}
\end{figure}

Fig.~\ref{fig_time} evaluates performance stability over a 90-minute operational window during morning rush hour (8:00–9:30). Fig.~\ref{fig_time_a} shows that SSTO maintains the highest completion rate throughout, consistently exceeding 97.5\% with minimal fluctuation. LQ exhibits the most pronounced volatility, dropping to 87\% at 8:30 and 9:30, while DQN and PPO show moderate variance. Fig.~\ref{fig_time_b} confirms that SSTO achieves the lowest and most stable transmission delay, remaining below 42 ms across all time slots. In contrast, LQ and Greedy experience significant delay spikes exceeding 50 ms during peak congestion periods. These results demonstrate that SSTO's Lyapunov-guided stability constraints effectively prevent performance degradation under sustained high load and time-varying traffic conditions.

\begin{figure}
    \centering
    \subfloat[]{\includegraphics[width=0.24\textwidth]{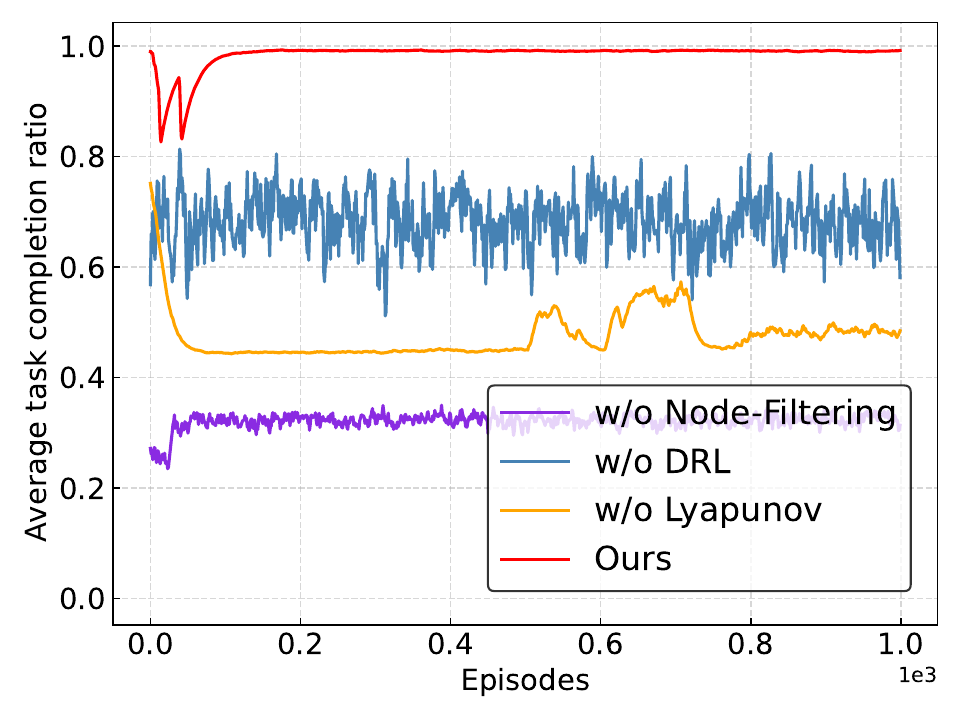}\label{fig_xr_a}}
    \hfill
    \subfloat[]{\includegraphics[width=0.24\textwidth]{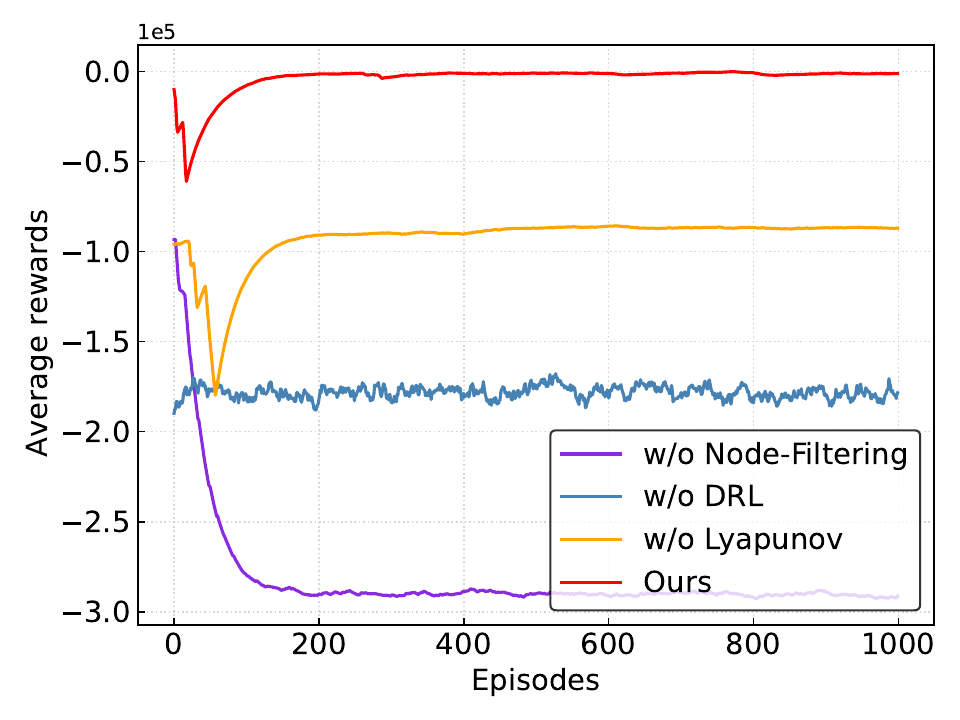}\label{fig_xr_b}}
    \hfill
    \subfloat[]{\includegraphics[width=0.24\textwidth]{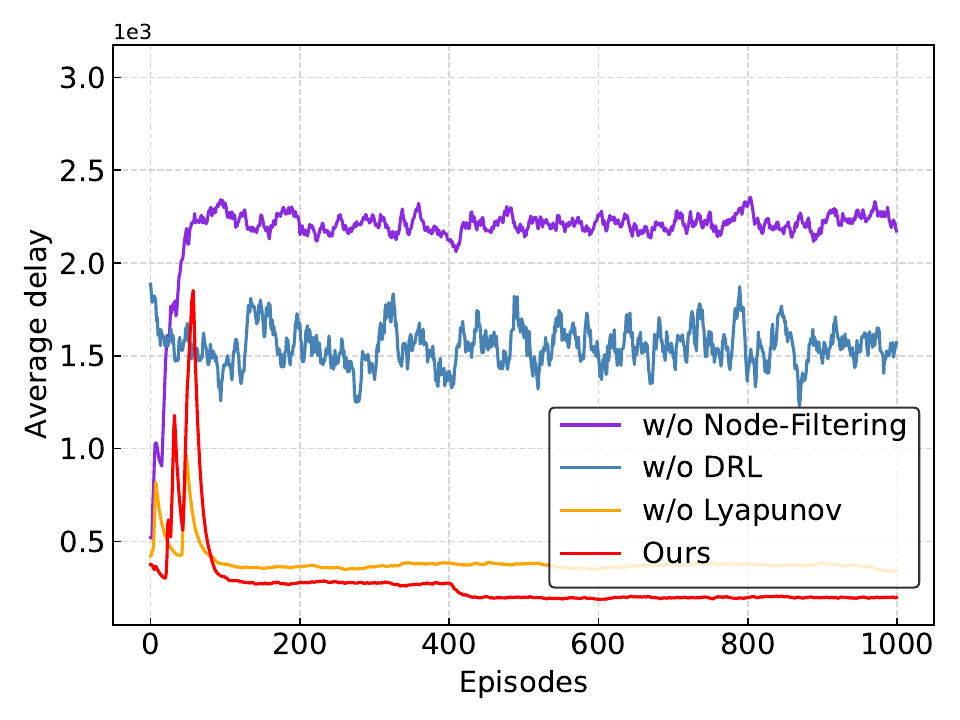}\label{fig_xr_c}}
    \hfill
    \subfloat[]{\includegraphics[width=0.24\textwidth]{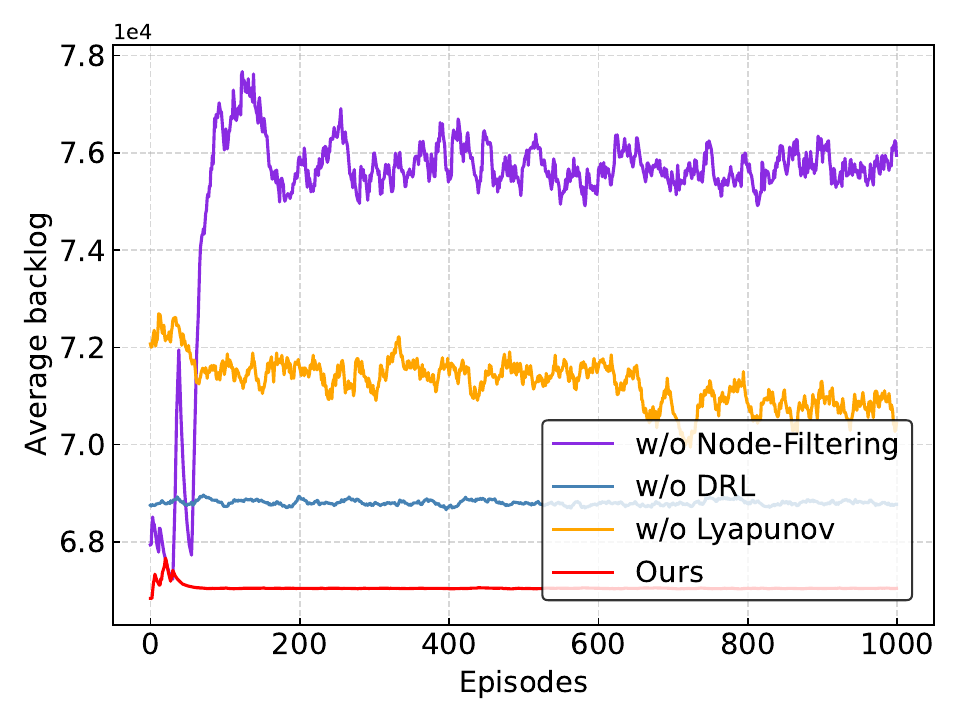}\label{fig_xr_d}}
    \caption{Impact of Key Components. (a) Average completion ratio. (b) Average rewards. (c) Average delay. (d) Average backlogs. }
    \label{fig_xr}
\end{figure}

Fig.~\ref{fig_xr} presents the ablation study comparing SSTO against three variants: without node-filtering, without DRL, and without Lyapunov optimization. The full SSTO achieves the highest task completion ratio near 1.0 and converges fastest, while all ablated variants exhibit significant performance degradation. Removing node-filtering causes severe instability with high variance in all metrics due to unmitigated malicious node interference. Removing DRL results in moderate but persistent performance gaps, as the policy cannot adapt to dynamic vehicular conditions. Removing Lyapunov constraints leads to suboptimal convergence with elevated backlog and delay, confirming that stability-aware optimization is essential for long-term queue management. These results validate that each component—node filtering, DRL-based decision making, and Lyapunov stability constraints—contributes indispensably to SSTO's overall performance.

In conclusion, our experimental results confirm the algorithm's effectiveness across varying vehicles and RSUs configurations. Despite increased system loads that cause higher delays and backlogs, our approach successfully adapts to environmental dynamics while maintaining superior processing efficiency. The system demonstrates resilience when vehicles numbers increase or RSUs availability decreases, gradually stabilizing at optimized performance levels even under challenging conditions. Our algorithm effectively maximizes system benefits through intelligent task processing optimization. These findings validate its potential for deployment in large-scale VEC networks with time-varying conditions, particularly where efficient task offloading and resource management are critical.

\section{Conclusion}\label{Se:7}

In this paper, a novel secure and stable task offloading (SSTO) scheme for a blockchain-based VEC system is proposed to address the security and stability challenges posed by vehicle mobility and the heterogeneity of edge nodes. The scheme contains a lightweight consensus mechanism and filtering algorithm to ensure the security of the vehicle. Additionally, to ensure the stability of the system during collaborative offloading, Lyapunov optimization techniques and DRL are utilized to satisfy all the long-term constraints of the VEC system, improving the quality of service and system stability. Simulation results show that our scheme stabilizes all queues in the system while ensuring the security of the system, achieving optimal computational performance.


\bibliographystyle{IEEEtran}
\bibliography{ref}

\vfill

\end{document}